\documentclass[trackchanges, twocolumn]{aastex7}
\usepackage{multirow}
\usepackage{longtable}
\usepackage{threeparttable}
\usepackage{gensymb} 
\usepackage{graphicx}
\usepackage{txfonts}

\begin{document}

\title{The DECam MAGIC Survey: The Spatial Distribution of Low-metallicity Stars in Dwarf Spheroidal Galaxies}


\correspondingauthor{A.~Chiti}
\email{achiti@stanford.edu}

\author[0000-0002-8262-2246]{F.~O.~Barbosa}
\affiliation{Universidade de S\~ao Paulo, Instituto de Astronomia, Geof\'isica e Ci\^encias Atmosf\'ericas, Departamento de Astronomia, SP 05508-090, S\~ao Paulo, Brasil}
\email{fabriciaob@usp.br}

\author[0000-0002-7155-679X]{A.~Chiti}
\affiliation{Kavli Institute for Particle Astrophysics \& Cosmology, Stanford University, Stanford, CA 94305, USA}
\email{achiti@stanford.edu}

\author[0000-0002-9269-8287]{G.~Limberg}
\affil{Kavli Institute for Cosmological Physics, University of Chicago, Chicago, IL 60637, USA}
\affil{Department of Astronomy \& Astrophysics, University of Chicago, Chicago, IL 60637, USA}
\email{limberg@uchicago.edu}

\author[0000-0002-6021-8760]{A.~B.~Pace}
\affiliation{Department of Astronomy, University of Virginia, 530 McCormick Road, Charlottesville, VA 22904, USA}
\email{pvpace1@gmail.com}

\author[0000-0001-9649-8103]{K.~Atzberger}
\affiliation{Department of Astronomy, University of Virginia, 530 McCormick Road, Charlottesville, VA 22904, USA}
\email{yzb4en@virginia.edu}

\author[0000-0003-1697-7062]{W.~Cerny}
\affiliation{Department of Astronomy, Yale University, New Haven, CT 06520, USA}
\email{william.cerny@yale.edu}

\author[0000-0001-5143-1255]{A.~Chaturvedi}
\affiliation{Department of Physics, University of Surrey, Guildford GU2 7XH, UK}
\email{aa07223@surrey.ac.uk}

\author[0000-0002-1763-4128]{D.~Crnojevi\'c}
\affiliation{Department of Physics \& Astronomy, University of Tampa, 401 West Kennedy Boulevard, Tampa, FL 33606, USA}
\email{dcrnojevic@ut.edu}

\author[0000-0002-4863-8842]{A.~P.~Ji}
\affiliation{Department of Astronomy \& Astrophysics, University of Chicago, 5640 S Ellis Avenue, Chicago, IL 60637, USA}
\affiliation{Kavli Institute for Cosmological Physics, University of Chicago, Chicago, IL 60637, USA}
\email{alexji@uchicago.edu}

\author[0000-0002-3204-1742]{N.~Kallivayalil}
\affiliation{Department of Astronomy, University of Virginia, 530 McCormick Road, Charlottesville, VA 22904, USA}
\email{njk3r@virginia.edu}

\author[0000-0002-9144-7726]{C.~E.~Mart\'inez-V\'azquez}
\affiliation{NSF NOIRLab, 670 N. A'ohoku Place, Hilo, Hawai'i, 96720, USA}
\email{clara.martinez@noirlab.edu}

\author[0000-0002-8282-469X]{N.~E.~D.~No\"el}
\affiliation{Department of Physics, University of Surrey, Guildford GU2 7XH, UK}
\email{n.noel@surrey.ac.uk}

\author[0009-0008-9641-6065]{A.~Pai}
\affiliation{Department of Astronomy \& Astrophysics, University of Chicago, 5640 S Ellis Avenue, Chicago, IL 60637, USA}
\affiliation{Kavli Institute for Cosmological Physics, University of Chicago, Chicago, IL 60637, USA}
\email{pai@uchicago.edu}

\author[0000-0003-4479-1265]{V.~M.~Placco}
\affiliation{NSF NOIRLab, 950 N. Cherry Ave., Tucson, AZ 85719, USA}
\email{vinicius.placco@noirlab.edu}

\author[0000-0002-8217-5626]{D.~S.~Prabhu}
\affiliation{Department of Astronomy/Steward Observatory, 933 North Cherry Avenue, Room N204, Tucson, AZ 85721-0065, USA}
\email{dprabhu@arizona.edu}

\author[0000-0001-5805-5766]{A.~H.~Riley}
\affil{Lund Observatory, Division of Astrophysics, Department of Physics, Lund University, SE-221 00 Lund, Sweden}
\email{alexander.riley@fysik.lu.se}

\author[0000-0001-7479-5756]{S.~Rossi}
\affiliation{Universidade de S\~ao Paulo, Instituto de Astronomia, Geof\'isica e Ci\^encias Atmosf\'ericas, Departamento de Astronomia, SP 05508-090, S\~ao Paulo, Brasil}
\email{silvia.rossi@iag.usp.br}

\author[0000-0003-4102-380X]{D.~J.~Sand}
\affiliation{Department of Astronomy/Steward Observatory, 933 North Cherry Avenue, Room N204, Tucson, AZ 85721-0065, USA}
\email{dave.j.sand@gmail.com}

\author[0000-0003-4383-2969]{C.~R.~Bom}
\affiliation{Centro Brasileiro de Pesquisas F\'isicas, Rua Dr. Xavier Sigaud 150, 22290-180 Rio de Janeiro, RJ, Brazil}
\email{debom@cbpf.br}

\author[0000-0002-3936-9628]{J.~L.~Carlin}
\affiliation{Rubin Observatory/AURA, 950 North Cherry Avenue, Tucson, AZ, 85719, USA}
\email{jeff.carlin@noirlab.edu}

\author[0000-0001-8251-933X]{A.~Drlica-Wagner}
\affiliation{Fermi National Accelerator Laboratory, P.O.\ Box 500, Batavia, IL 60510, USA}
\affiliation{Kavli Institute for Cosmological Physics, University of Chicago, 5640 S. Ellis Avenue, Chicago, IL 60637, USA}
\affiliation{Department of Astronomy \& Astrophysics, University of Chicago, 5640 S. Ellis Avenue, Chicago, IL 60637, USA}
\affiliation{NSF-Simons AI Institute for the Sky (SkAI),172 E. Chestnut St., Chicago, IL 60611, USA}
\email{kadrlica@fnal.gov}

\author[0000-0001-5160-4486]{D.~J.~James}
\affiliation{ASTRAVEO LLC, PO Box 1668, Gloucester, MA 01931, USA}
\affiliation{Applied Materials Inc., 35 Dory Road, Gloucester, MA 01930, USA}
\email{djames44@gmail.com}

\author[0000-0002-8093-7471]{P.~Massana}
\affiliation{NSF NOIRLab, Casilla 603, La Serena, Chile}
\email{pol.massana@noirlab.edu}

\author[0000-0001-9649-4815]{B.~Mutlu-Pakdil}
\affiliation{Department of Physics and Astronomy, Dartmouth College, Hanover, NH 03755, USA}
\email{Burcin.Mutlu-Pakdil@dartmouth.edu}

\author[0000-0001-9438-5228]{M.~Navabi}
\affiliation{Department of Physics, University of Surrey, Guildford GU2 7XH, UK}
\email{jeff.carlin@noirlab.edu}

\author[0000-0003-1479-3059]{G.~S.~Stringfellow}
\affiliation{University of Colorado Boulder, Boulder, CO 80309, USA}
\email{Guy.Stringfellow@colorado.edu}

\author[0000-0003-4341-6172]{A.~K.~Vivas}
\affiliation{Cerro Tololo Inter-American Observatory/NSF NOIRLab, Casilla 603, La Serena, Chile}
\email{kathy.vivas@noirlab.edu}

\collaboration{70}{(MAGIC \& DELVE Collaborations)}

\begin{abstract}

The most metal-poor stars in dwarf galaxies trace their early formation and evolution. It has been difficult to obtain spatially complete spectroscopic samples of the MW's satellite dwarf galaxies. 
Here, we use narrowband photometry from the Mapping the Ancient Galaxy in CaHK (MAGIC) survey around MW satellite dwarf spheroidal (dSph) galaxies to investigate the spatial distribution of their very metal-poor stars (VMP; [Fe/H] $< -2.0$). 
Combining photometry and astrometry, we identify the largest samples yet obtained of VMP stars in four dSph galaxies: 121, 383, 460, and 294 VMP stars in Carina, Fornax, Sculptor, and Sextans (Sxt) dSphs, respectively. 
We highlight Sxt, which displays a subpopulation of stars at intermediate metallicity ($-2.8 \lesssim \rm[Fe/H] \lesssim -2.5$) that may be oriented differently than its more metal-rich population. This peculiar spatial distribution suggests that Sxt may have experienced diverging early evolution relative to other dSphs, potentially through a merger with a lower-mass dwarf galaxy. However, there is significant variation in the spatial structure of all four galaxies, pointing that the spatial distribution of low-metallicity stars does not form a universal pattern in dSph galaxies.

\end{abstract}



\section{Introduction} 
\label{sec:intro}

The correlation between the metallicities of stars in a dwarf galaxy and their spatial locations provides insights into the mechanisms by which these systems form and evolve.
Metallicity gradients have been observed in many galaxies in the Local Group (e.g., \citealt{Kirby2009}, \citealt{Kirby2011}, \citealt{Taibi2022}, \citealt{Fu2024_M31}, \citealt{Hong2025}) and simulations also suggest that they are a common characteristic among dwarf galaxies \citep{Mercado2021}. Different scenarios have been proposed to explain this trend, including internal dynamics (\citealt{Schroyen2011}, \citealt{Leaman2013_grad}, \citealt{ElBadry2016}, \citealt{Mercado2021}), secular evolution (\citealt{Kennicutt1983_grad}, \citealt{Schroyen2013_grad}, \citealt{Revaz2018}), and mergers or past interactions (e.g., \citealt{Benitez2016_grad}, \citealt{Cardona-barrero2021}, \citealt{Taibi2022}).
Both secular evolution and internal dynamics tend to produce a monotonic negative gradient, which appears to be prevalent in galaxies (e.g., \citealt{Ho2015_grad, Benitez2016_grad}). 
In these scenarios, the younger and more metal-rich population is concentrated in the central part, while more metal-poor stars populate the outskirts.
The same general trend may also arise from accreted stars, but the latter can occupy a distinct range of metallicities and spatial configurations \citep[e.g.,][]{Genina2019}. 
In all of these scenarios, the observed metallicity distribution function (MDF) of a system, and any subsequently inferred properties, will likely depend on spatial coverage. 

Accurate measurements of metallicity gradients and MDFs are limited by the number of stars observed with low- and medium-resolution spectroscopic programs, which typically have formed the basis for metallicity studies of Milky Way (MW) satellite dwarf spheroidal (dSph) galaxies. 
The largest spectroscopic sample available for a dwarf MW satellite comprises a little more than one thousand stars (\citealt{Tolstoy2023}), while other dwarf galaxies have spectra for some hundreds of stars (e.g., \citealt{Koch2006}, \citealt{Kirby2009, Kirby2013}, \citealt{Walker2009, Walker2023}, \citealt{Norris2017}, \citealt{Pace2020}, \citealt{ji2021}, \citealt{limberg2025cra2}, \citealt{Geha2026}). 
Furthermore, pre-\textit{Gaia} \citep{Gaia} spectroscopic campaigns tended to focus on the center of the galaxy to ensure large samples of member stars were observed.
This selection prevented a reliable characterization of the more spatially extended and metal-poor populations of these systems. To improve the statistics for systems such as MW satellites and achieve spatially unbiased samples, we can rely on photometric metallicities. Photometric observations are less time-consuming than spectroscopic observations and have a simpler spatial selection function, allowing thousands of stars in a field to be targeted simultaneously. 

Finding the most metal-poor stars is crucial for understanding the earliest stages of galactic evolution, since these stars formed before the interstellar medium was enriched by many generations of supernovae. 
The Dark Energy Camera (DECam; \citealt{Flaugher2015}) Mapping the Ancient Galaxy In CaHK (MAGIC; \citealt{magic}) survey is imaging $\sim5000$\,deg$^2$ of the southern sky with a narrowband CaII H\&K filter (similar to other photometric surveys, e.g., Pristine survey; \citealt{Starkenburg2017_pristine}) to characterize and map the low-metallicity population of the MW halo and its satellites. 
These data, when combined with existing broadband $g,i$ DECam imaging of the southern hemisphere through the DECam Local Volume Exploration (DELVE) survey \citep{Drlica2021}, allow us to estimate photometric metallicities for red giant branch (RGB) stars to depths of at least $g = 20$.
Consequently, this dataset can be used to characterize the metallicity distributions of dwarf galaxies with larger and spatially unbiased samples of stars \citep[e.g.,][]{Barbosa2025}. 
Furthermore, by combining photometric metallicity estimates with available astrometric data from \textit{Gaia} data release 3 \citep[DR3;][]{gaiadr3}, it is possible to select pure samples of members and perform a homogeneous, spatially complete metallicity study across several dwarf galaxies, searching for chemo--structural correlations in each system out to its outskirts.

In this Letter, we present an exploration of the spatial distribution of very metal-poor stars (VMP; $\rm[Fe/H] < -2.0$) in four dSph galaxies observed by the MAGIC survey. We analyze Carina (Car), Fornax (Fnx), Sculptor (Scl), and Sextans (Sxt), the four largest classical dSph in the southern hemisphere besides Sagittarius. 
We show that Sxt dSph presents an unusual configuration compared to the other dSphs, in which stars with $-2.8 \lesssim \rm[Fe/H] \lesssim -2.5$ constitute its most spatially extended population. 
We also tentatively find that stars in this metallicity range are distributed in a different on-sky orientation.
This extended metal-poor population suggests that a merger might have acted in the Sxt dSph, either modifying its initial configuration or adding stars in this range of metallicities.

\section{Data}
\label{sec:data}

We analyze photometric metallicities processed as part of the MAGIC survey, using data from the pilot and primary survey programs (NOIRLab PropIDs: 2023A-933926, 2023B-646244) in addition to programs designed for deep, wide-field narrowband photometry around specific dSphs (NOIRLab PropIDs: 2024A-974884, 2024B-255918, 2025B-444868; Pace et al., in prep).
The metallicity estimates are obtained by combining DECam N395 photometry (hereafter, CaHK) from MAGIC, $g$- and $i$-band photometry from DELVE DR2 \citep{Drlica2022} with a grid of stellar models generated with the TurboSpectrum radiative transfer code (\citealt{Alvarez1998_turbospec}, \citealt{Plez2012_turbospec}), MARCS model atmospheres \citep{Gustafsson2008_marcsmodel}, and linelists from VALD \citep{Piskunov1995, Ryabchikova2015}, following \citet{Chiti2020, magic}. Here, we adopt the implementation in \cite{Barbosa2025}, which amends these metallicities using $\log\,g$ values informed by the known distance to each dSph.
This approach was validated in that study by comparing the resulting photometric metallicities in the Scl dSph with a large set of spectroscopic metallicities \citep{Tolstoy2023}. 

We note that the depth and dithering between the DECam programs targeting the various dSphs differs, with Fnx, Scl, and Sxt having multiple 12min dithered exposures into their outskirts (Pace et al., in prep.). 
However, the far outskirts of the Car dSph are covered by single 12min MAGIC survey exposures. Due to its single exposure in the outskirts, Carina may present a lower completeness compared to the other dSphs, which could also be affected by the higher metallicity uncertainties in this field. However, we note that the increase in the uncertainty is small ($\sim 0.03$ dex).
This is likely because we restrict our samples to stars with $g < 20$, which is well above the limiting magnitude of a single-visit exposure \citep{magic}, so the CaHK magnitude uncertainties of our members are small regardless (up to $\sim0.04$\,mag at the magnitude limit) and allow a selection of metal-poor stars in even the shallower data.

The members of the dSph galaxies Car, Fnx, Scl, and Sxt were first selected using the membership score methodology presented in \cite{Tolstoy2023}, adopting a threshold that corresponds to a simultaneous $3 \sigma$ selection in \textit{Gaia} DR3 proper motion and parallax (\citealt{gaiadr3}; see also the distribution of the members in proper motion space in Appendix \ref{sec:member}), taking into account the respective uncertainties and correlations. 
To ensure good astrometric quality, we also require \texttt{ruwe} $<1.4$ and \texttt{astrometric\_excess\_noise\_sig} $<2$. 
A color--magnitude selection window encompassing the RGB and a brightness limit of $g < 20$ were also applied to minimize contamination from foreground stars with uncertain proper motions. Since our TurboSpectrum-based synthetic grid does not cover horizontal branch stars, stars with $(g - r)_0 < 0.44$ were removed. To remove possible background galaxies, we applied \texttt{extended\_class\_g} $< 2$ \citep[see][]{Drlica2022}, and filtered variable stars by crossmatching the sample with the Gaia DR3 variable source catalog (\citealt{gaiavar1}, \citealt{gaiavar2}). 

As previously noted, distances were used as priors to estimate the surface gravity required for photometric metallicities following \cite{Barbosa2025}. We adopted distances, mean metallicities and structural parameters for the dSph galaxies compiled in the Local Volume Database (\citealt{Pace2025}; in particular, [Fe/H]: \citealt{gal_feh}; distance modulus: \citealt{car_dist}, \citealt{fnx_dist}, \citealt{scl_dist}, \citealt{sxt_dist}; structural parameters: \citealt{Munoz2018}, \citealt{Wang2019}, \citealt{Cicuendez2018_struc}). 
We slightly adjusted the photometric CaHK zeropoint in each field after comparison to spectroscopic studies to ensure metallicities were on the same scale across systems. This process is described in Appendix \ref{sec:feh}.

Our aim is to search for clues regarding the early evolution of these systems and assess the distribution of their most metal-poor populations out to their outskirts. Therefore, we only retain stars with $\rm [Fe/H] < -2.0$ and final uncertainties $\sigma_{\rm [Fe/H]} < 0.5$. 
This threshold has been adopted to eliminate most MW contaminating stars that pass proper motion/astrometric selection criteria, allowing an investigation of the outer regions of these galaxies that would otherwise be foreground-contaminated. Besides the astrophysical motivation (the low number of VMP stars in the halo), an inspection of the radial distribution of the complete samples confirms that this limit is adequate for the dSphs analysed\footnote{Fnx dSph experienced a very different formation history and, therefore, presents a distinct radial distribution. We kept the same limit to ensure we analyse reliable metallicities in this system.}. 
Modifying this threshold of [Fe/H] $< -2.0$ does not alter the conclusions in this work\footnote{Using, e.g., [Fe/H] $< -1.8$ shifts Sxt dSph metallicity quartiles by 0.1 dex.}. 
As presented in Fig. \ref{fig:mdf} in the Appendix \ref{sec:feh}, a peak in the MDF appears at [Fe/H] $\gtrsim -1.5$ for Car and Sxt dSph that likely arises from MW foreground stars, since these systems are known to be metal-poor ($\langle \rm [Fe/H] \rangle \leq -1.7$; \citealt{Pace2025}). 
The MDF for each dwarf galaxy derived from the photometric estimates, as well as the metallicity uncertainties and the validation of the photometric metallicities, is presented in Appendix \ref{sec:feh}. 
The analysis of the complete MDF of each galaxy will be presented in an upcoming work. 

Given the photometric and astrometric selections, these samples have the advantage of being spatially unbiased into the far outskirts ($\gtrsim 7\, \rm r_h$) of these systems, unlike previous spectroscopic samples. 
Our final samples comprise 121, 383, 460, and 294 stars for the Car, Fnx, Scl, and Sxt dSphs, respectively, forming the largest samples of VMP stars for these satellites.

\section{Spatial--Metallicity distributions}
\label{sec:feh_dist}

We analyzed the spatial distribution of the most metal-poor stars by dividing them into metallicity bins in two forms. First, we split the stars into three bins: $\rm[Fe/H] < -3.0$, $-3.0 < \rm[Fe/H] < -2.5$, and $-2.5 < \rm[Fe/H] < -2.0$. These limits were adopted for an initial exploration of the samples, as a simple division of the metallicity range. Second, we divided the sample into four metallicity quartile bins, i.e., four roughly equal subsets. 
Table~\ref{tab:groups} in Appendix \ref{sec:stat} presents the number of stars in each metallicity group and the intervals corresponding to the quartiles for all the dSph galaxies.

\begin{figure*}[ht]
\centering
  \includegraphics[width=0.275\linewidth]{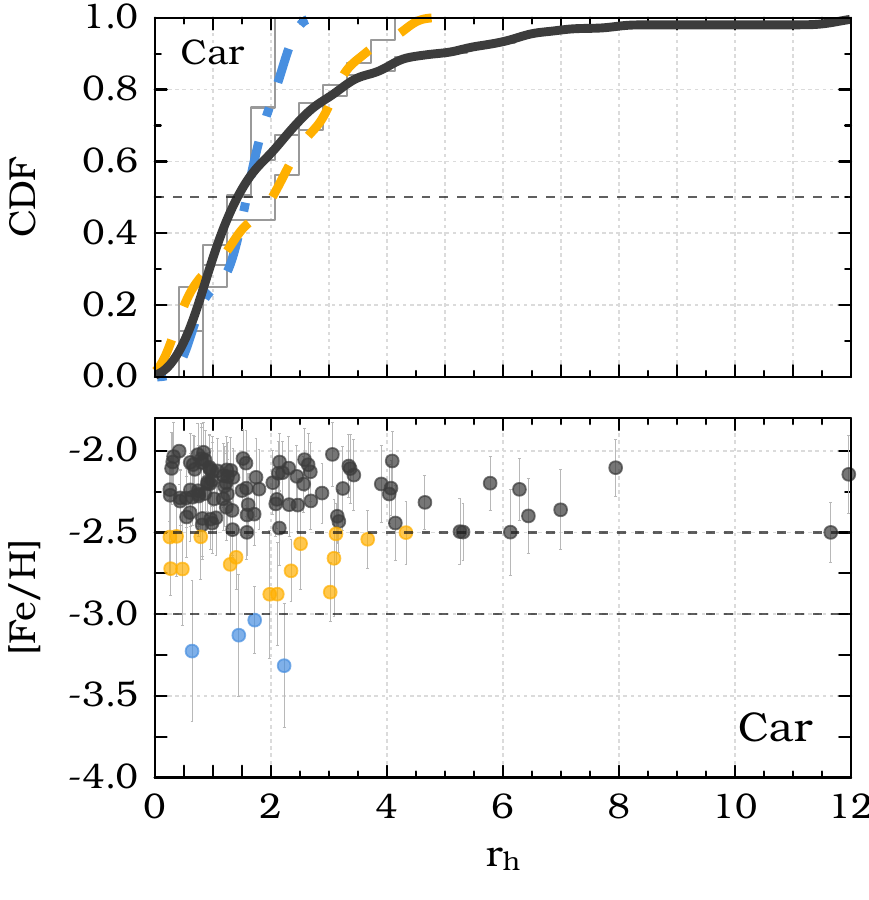}
  \includegraphics[width=0.232\linewidth, trim={2.33cm 0 0 0}, clip]{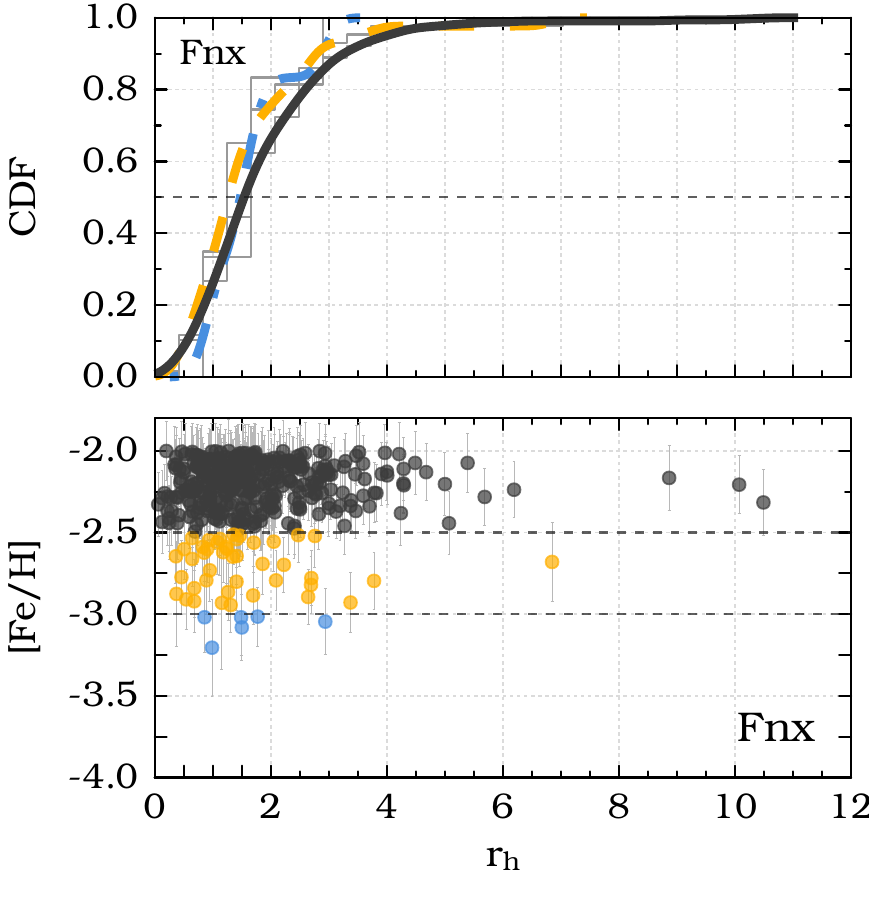}
  \includegraphics[width=0.232\linewidth, trim={2.33cm 0 0 0}, clip]{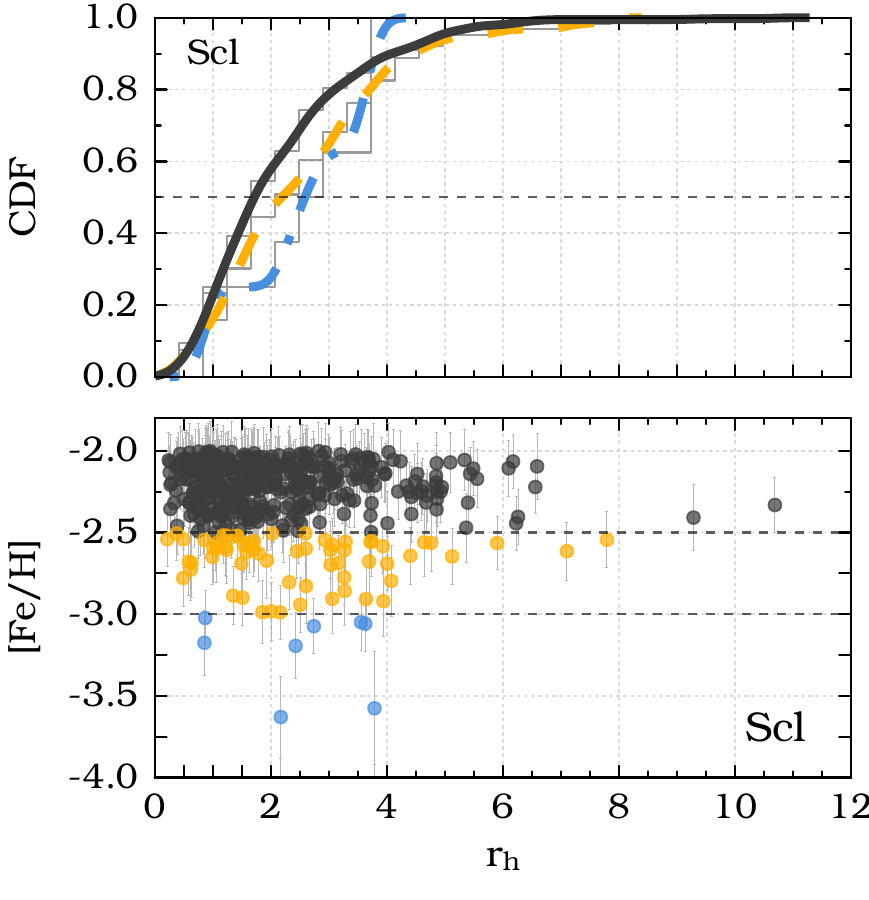}
  \includegraphics[width=0.232\linewidth, trim={2.33cm 0 0 0}, clip]{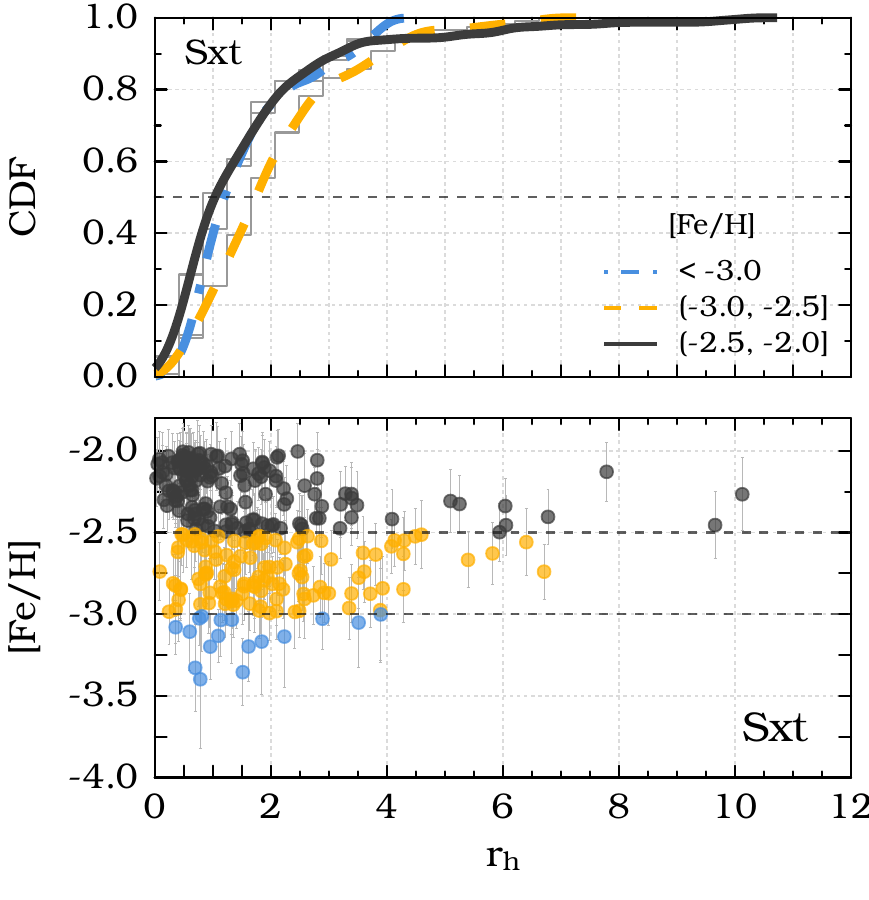}
  \caption{Top row: cumulative distribution functions for Car, Fnx, Scl, and Sxt dSph. Bottom row: metallicity distribution by projected distance. We adopted half-light radii $\rm r_h = 10.1'$ for Car \citep{Munoz2018}, $19.1'$ for Fnx \citep{Wang2019}, $11.2'$ for Scl \citep{Munoz2018}, and $22.8'$ for Sxt dSph \citep{Cicuendez2018_struc}. The dashed lines indicate the limits that define the metallicity subsets: $-2.5 < \rm[Fe/H] < -2.0$ (grey), $-3.0 < \rm[Fe/H] < -2.5$ (yellow), and $\rm[Fe/H] < -3.0$ (blue).}
  \label{fig:radial_bins}
\end{figure*}

\begin{figure*}[th]
\centering
   \begin{tabular}{c}
        \includegraphics[width=\linewidth]{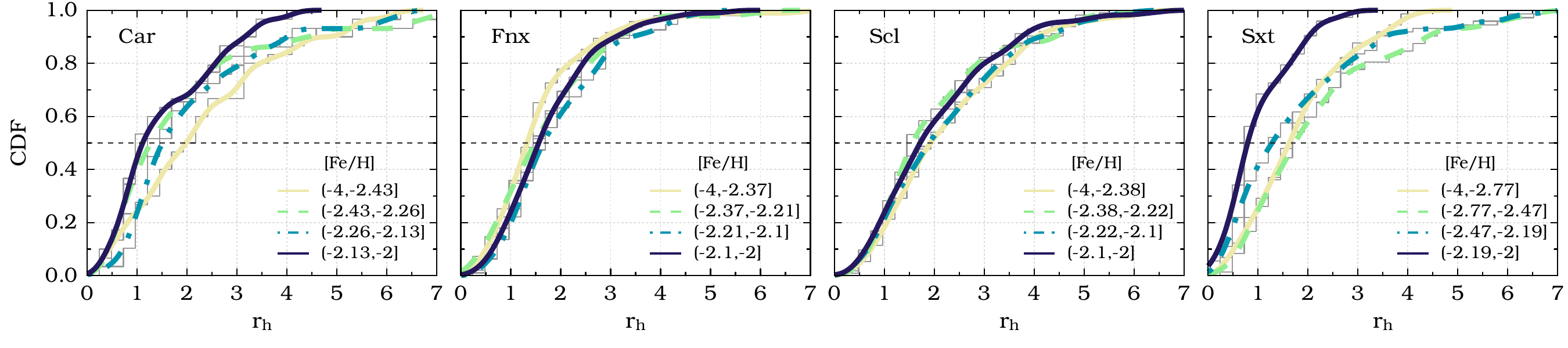}
    \end{tabular}
  \caption{Cumulative distribution functions for Car, Fnx, Scl, and Sxt dSph. The samples are divided into four equal subsets, indicated in each panel by color.}
  \label{fig:cdf}
\end{figure*}

The radial distribution of stars in these various metallicity groups are presented in Fig. \ref{fig:radial_bins} and \ref{fig:cdf}. The x-axis shows the projected distance normalized by the half-light radius ($\rm r_h$) for individual stars computed using the ellipticities and polar angles. The dashed lines in the bottom panels indicate the limits that define the initial metallicity subsets. 
We note that there are a few stars located farther than $5 \ \rm r_h$ in all four dwarf galaxies examined here. Notably, only four stars each are found beyond this radius in the metallicity interval $-3.0 < \rm[Fe/H] < -2.5$ for Scl and Sxt dSph, and one in Fnx dSph. 
No $\rm[Fe/H] < -3.0$ star is found beyond $5 \ \rm r_h$ in any of the dSph galaxies, likely due to the rarity of extremely metal-poor stars. 
In the Car dSph, the most spatially distant stars are in the $-2.5 < \rm[Fe/H] < -2.0$ window, whereas in the Sxt dSph, the most distant stars appear to straddle the [Fe/H] $\approx -2.5$ threshold between the two subsets. 
We note that \cite{Sestito2025} also recently presented a flat metallicity gradient in the Sxt dSph around $\rm [Fe/H] = -2.5$ from $4 \ \rm r_h$ to $10 \ \rm r_h$, and we build on this with a larger sample at $\gtrsim5\,r_h$.

Based on the top panels in Fig. \ref{fig:radial_bins}, the dSphs do not display universal behavior in the spatial distribution of their VMP stars. The Scl dSph matches the canonical picture of a negative metallicity gradient (e.g. see the 50\% of the cumulative distribution functions, CDF). 
However, this scenario is not as clear for the VMP populations of the other dSphs. For instance, in the Fnx dSph, the groups display no evident radial difference. 
While the small number of stars with [Fe/H] $< -2.5$ in the Car dSph precludes strong statements, the metallicities of the spatially extended population of stars in the Sxt dSph appear to straddle [Fe/H] $\approx-2.5$. 
We also examine CDFs within metallicity quartiles among the VMP populations of these dSphs in Fig. \ref{fig:cdf}. The systems still show non-universal behavior, with the Sxt dSph showing a marked difference in spatial extent between its highest metallicity quartile and the more metal-poor ones. A Kolmogorov-Smirnov and an Anderson-Darling tests support that the most metal-poor distribution differs from the other quartiles, with a p-value $ < 0.001$, and it is not possible to confirm a significant difference for other dSphs.

\begin{figure*}[th]
\centering
  \includegraphics[width=0.275\linewidth]{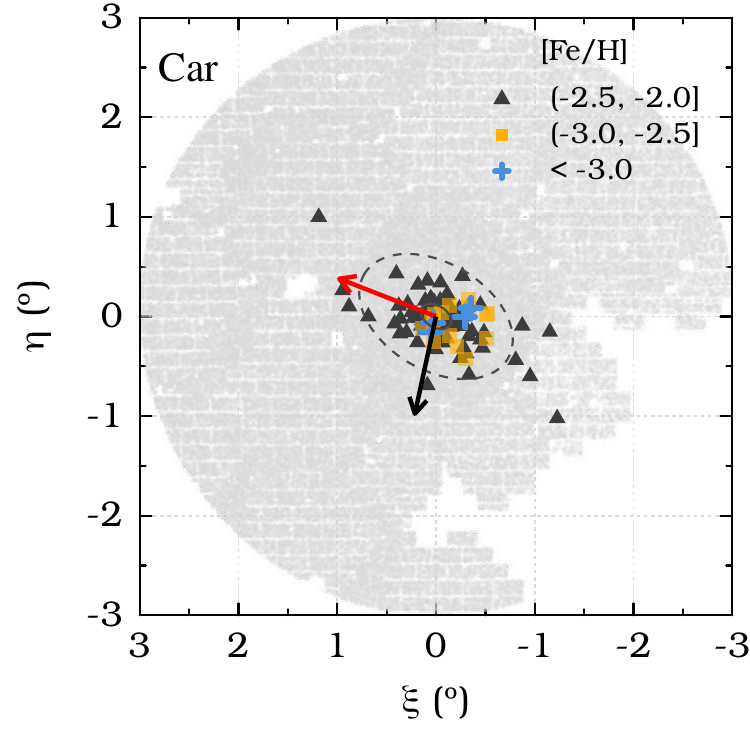}
  \includegraphics[width=0.23\linewidth, trim={2.1cm 0 0 0}, clip]{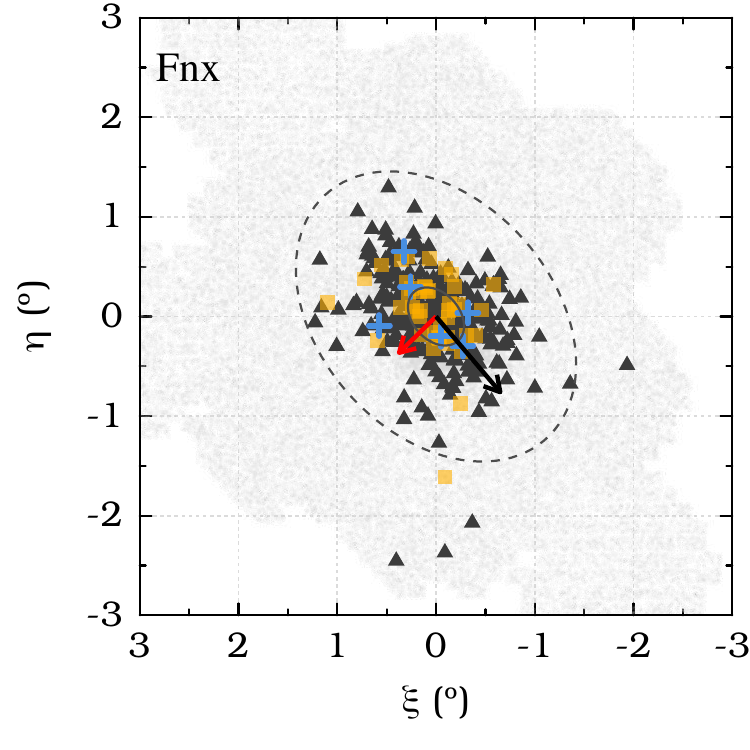}
  \includegraphics[width=0.23\linewidth, trim={2.1cm 0 0 0}, clip]{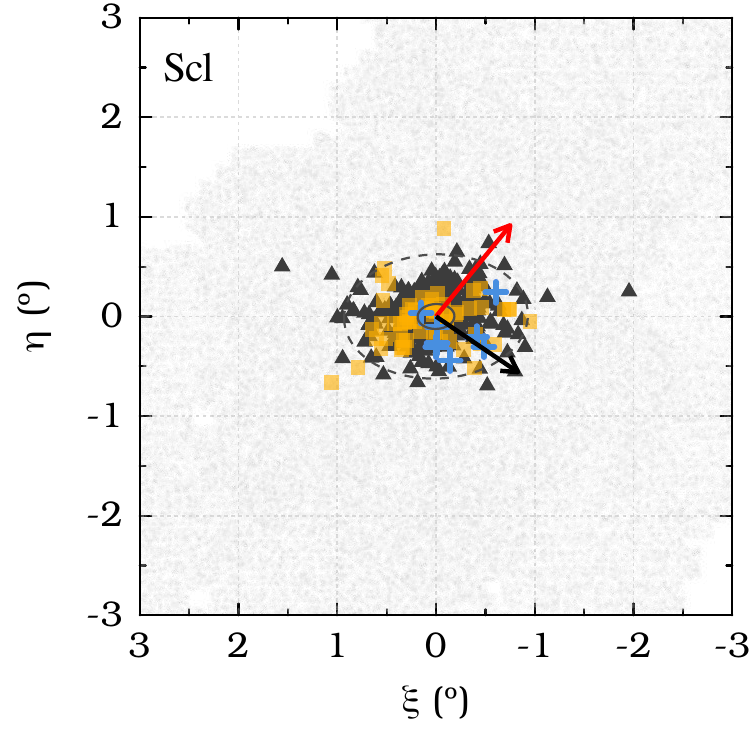}
  \includegraphics[width=0.23\linewidth, trim={2.1cm 0 0 0}, clip]{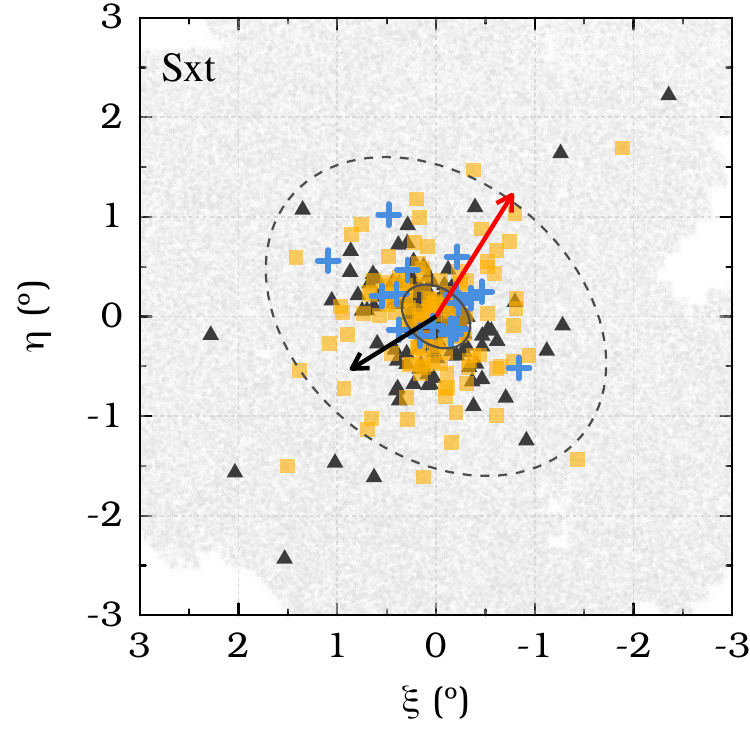}
  \caption{Spatial distribution for Car, Fnx, Scl, and Sxt dSph. The samples are divided into intervals of metallicity: $-2.5 < \rm[Fe/H] < -2.0$ (dark triangles), $-3.0 < \rm[Fe/H] < -2.5$ (yellow squares), and $\rm[Fe/H] < -3.0$ (blue plus signs). Inner solid and dashed ellipses represent one half-light radius and five half-light radii, respectively. The red arrow indicates the reflex-corrected proper motion (as in \citealt{Pace2022}), fairly aligned with Car and Sxt extended stars. The black arrow indicates the direction of the Galactic center. The metallicity subsets are overplotted to allow comparison of their spatial extents. The background is of most of the dwarf galaxies is composed of multiple dithered pointings, with the exception of Car dSph, which has a background observed using the single pointing scheme from the MAGIC survey (more details on Pace et al, in prep.; \citealt{magic}).}
  \label{fig:spt_sobreposto}
\end{figure*}

In Fig. \ref{fig:spt_sobreposto}, we present the spatial distributions of the galaxies and note tentatively different features in the distribution of their low-metallicity populations. 
In the Fnx dSph, the few members outside $5 \ \rm r_h$ tend to be located in the south, but the sample size is too small for strong conclusions. 
As noted in previous studies, the Scl dSph may exhibit evidence of an asymmetric distribution of $\rm[Fe/H] < -3.0$ stars (\citealt{Arroyo2024}, \citealt{Barbosa2025}). 
We note that Car dSph members beyond $5 \ \rm r_h$ tend to be aligned with its major axis, and likely comprise a bona fide detection of distant members due to the apparent lack of ambient foreground stars otherwise in the dataset. 
On the other hand, Sxt dSph is noteworthy for the number of stars exceeding $5 \ \rm r_h$ with a distribution preferentially aligned with its minor axis. 
For both the Car and Sxt dSphs, the distant members appear to be aligned with their orbital motion, indicated by the red arrows. 
We now focus our discussion on the Sxt dSph due to its peculiar spatial distribution of VMP stars.

\section{Spatial distribution of Sxt dSph}
\label{sec:struc_fit}

Different spatial distributions for metal-rich and metal-poor stars have been previously observed in Sxt \citep{Cicuendez2018} and other dSph galaxies (e.g., Scl dSph: \citealt{Tolstoy2004}), with bluer (i.e., typically more metal-poor) stars appearing more spatially extended than redder stars. This behaviour is expected when the system exhibits a negative radial metallicity gradient. 
Given the peculiar spatial distribution of VMP stars that we observe in Sxt compared to the other dSphs, we investigate this population in more detail by performing structural parameter fits using the method described in \cite{Martin2016} to quantify the extent and orientation of each metallicity subgroup. 

\begin{figure*}[th]
\centering
  \includegraphics[width=\textwidth]{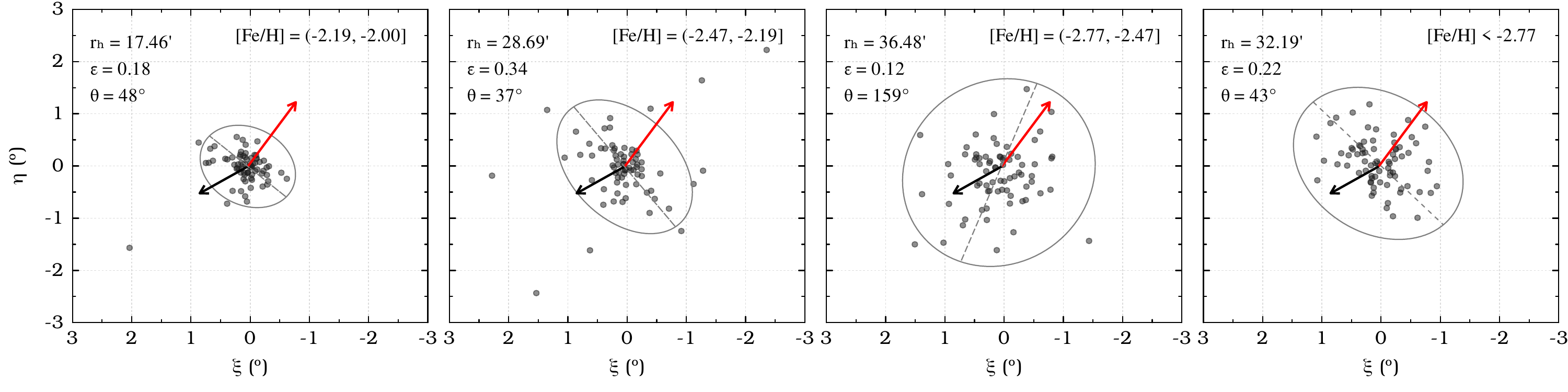}
  \caption{Spatial distribution of Sxt dSph members. The sample was divided into quartiles, indicated in the top right corner. The ellipses overlaid were drawn from the best fit for each group using $3 \ \rm r_h$. The red arrow indicates the reflex-corrected proper motion. The black arrow indicates the direction of the Galactic center. The major semi-axis is indicated by the dashed line.}
  \label{fig:fits}
\end{figure*}

In our subsequent analysis, we divide the VMP population in Sxt dSph into metallicity quartiles with subsets comprising 73 or 74 stars. 
We apply the Monte Carlo implementation from the \texttt{emcee} package \citep{emcee} in the structural parameter estimation, using 32 walkers with 5000 steps, discarding the first 1000 for burn-in.
The structural parameters obtained are presented in Table~\ref{tab:params}, with ellipses corresponding to 3\,$\rm r_h$ shown in Fig. \ref{fig:fits}. 
Our findings indicate that the most metal-rich group ($-2.19 < \rm [Fe/H] < -2.0$) is the most concentrated, with $\rm r_h = 17.5'$. 
Stars with $-2.77 < \rm [Fe/H] < -2.47$ compose the most extended population, with $\rm r_h = 36.5'$.
The structural fit also suggests a variation in the on-sky orientation. In the first two panels ([Fe/H] $> -2.47$), the measured polar angle is 
$\theta = 48^{+54}_{-64}$$^\circ$ and $37^{+25}_{-24}$$^\circ$, respectively, with uncertainties indicated by 2.5th and 97.5th percentiles. The subset with $-2.77 < \rm [Fe/H] < -2.47$ (third panel) presents $\theta = 159^{+72}_{-84}$$^\circ$, weakly suggesting a different orientation, agreeing with the most metal-rich subset within this limits. 
We also do not detect a statistically significant difference in ellipticity between metal-rich and metal-poor populations as was found in \cite{Cicuendez2018}, likely driven by the fact that all of our sample are VMP stars. 

Signs of the intricate history of Sxt dSph were presented in the literature previously. 
\cite{Battaglia2011} found that more metal-rich members ([Fe/H] $> -2.2$) are kinematically colder than more metal-poor members. Their analysis also points to a velocity gradient along the major axis of Sxt dSph, which could be caused by tidal disruption. Recently, \cite{Tolstoy2025} re-analyzed and complemented the sample from \cite{Battaglia2011}, identifying two groups characterized by a different mean metallicity, with the metal-poor group presenting a higher dispersion in the line-of-sight velocity. 
Here, we find that the spatial distribution also indicates that Sxt dSph may have experienced a disturbed evolution. Since in situ processes should result in a monotonic metallicity gradient, the unexpected extension and orientation of the stars with $-2.77 < \rm [Fe/H] < -2.47$ may indicate that an external mechanism has acted on the dwarf galaxy \citep{Genina2019}.


\subsection{Dynamical interaction hypothesis}
\label{sub:dyn}

One possible origin for the extended population around the Sextans dwarf galaxy is a dynamical interaction with the MW, for which there is conflicting evidence in the literature. 
Using CTIO/DECam photometry, \cite{Roderick2016} detected structures in Sxt dSph aligned with its minor axis within its tidal radius ($83.2' \approx 5 \rm \ r_h$), arguing the system could be in a morphological transition phase with a dissipating tidal tail. 
\cite{Okamoto2017} suggested that Sxt dSph has not suffered any strong perturbation, since no tidal feature was observed in their sample within $3 \ \rm r_h$ and an age gradient could still be detected. 
Our distant VMP candidates confirm the presence of an extended feature, in line with \cite{Roderick2016}; these stars clearly do not trace the foreground distribution of stars given the coverage in Fig.~\ref{fig:spt_sobreposto}. We remind the reader that the metallicity cut implemented to focus on VMP stars also removes MW stars. 

More recently, \cite{Qi2022} found 40 candidates in Sxt dSph beyond its stellar King limiting radius ($\approx 3.7 \ \rm r_h$) that could either trace an extended stellar halo or be evidence of previous interactions with the MW. 
The latter scenario predicts that stripped stars should align with the satellite's orbit (as shown for globular clusters; e.g., \citealt{Montuori2007}, \citealt{Awad2025}), which \cite{Qi2022} did not observe.
In our sample, stars with $-2.77 < \rm[Fe/H] < -2.47$, along with a few more metal-rich stars, appear fairly aligned with the orbital track of the Sxt dSph (148$\degree$; second and third panels of Fig. \ref{fig:fits}). 
Given its large uncertainty, the position angle is also consistent with the Galactic center direction ($122\degree$). Tidal tails can be observed aligning in the direction of the Galactic center after its formation when the galaxy is close to the apogalacticon (\citealt{Hozumi2015}). However, it is unlikely that the observed structure is the result of tidal forces considering that its pericentric passage occured only 0.4 Gyr ago (\citealt{Casetti2018}). 
Even though Sxt dSph may be slightly affected by the MW (\citealt{Tian2026}), tides alone would not naturally explain the observed narrow metallicity segregation unless the populations were already chemo-structurally distinct. 
Consequently, while interactions with the MW may have shaped the overall morphology of the system, the chemically distinct extended population likely preserves information on the processes that shaped the formation and evolution of the Sxt dSph.


\subsection{Accretion hypothesis}
\label{sub:merger}

There is already some evidence in the literature that merger events may have occurred in the Sxt dSph. 
\cite{Cicuendez2018} showed that bluer (i.e., more metal-poor) RGB stars in the Sxt dSph display a rounder and more extended spatial distribution than their redder counterparts. 
They connected the blue population with a ``ring-like'' structure, revealed by line-of-sight velocities, dynamically hotter than the overall galaxy. At the same time, the red population appears clumpy, collectively suggesting that the Sxt dSph may have experienced accretion events during its evolution.
Recently, \cite{Taibi2022} estimated a strong metallicity gradient for the system ($\nabla\rm[Fe/H] = -0.34 \ dex \, r_h^{-1}$ inside $\lesssim 69'$)\footnote{Using $\rm r_h = 22.8'$ \citep{Cicuendez2018_struc}.}, which could be produced by dwarf-dwarf mergers (\citealt{Benitez2016_grad}, \citealt{Cardona-barrero2021}). 
Moreover, \cite{Roederer2023} derived abundances of $\alpha$ and neutron-capture elements for five members with $\rm[Fe/H]~<~-2.5$ located beyond $5 \ \rm r_h$, and found some evidence for stars with chemical abundances differing from those of stars in the inner regions. 
Three of the five stars in \cite{Roederer2023} are found in our sample, two of them in the $-2.77 < \rm [Fe/H] < -2.47$ subset. 

The distinct morphology within the metallicity groups of the Sxt dSph could be interpreted as the evidence for an accretion event.
Such an event would deposit stars within a range of metallicities peaked at the progenitor's metallicity distribution, in a spatial configuration set by the properties of the accretion event, that can be distinct from that of the in-situ stellar population. 
Analyzing a suite of hydrodynamical simulations from A Project Of Simulating The Local Environment (APOSTLE), \cite{Genina2019} found that mergers could be the predominant mechanism to form the metal-rich population in dwarf galaxies below $\rm \log{M_*/M_\odot} = 6.5$, indicating that such events are likely happening in low-mass dwarfs galaxies. Unfortunately, the lower mass limit is poorly covered by their sample, preventing firm conclusions for systems like the Sxt dSph. 
Future detailed chemical abundances and radial velocities for the members in the extended population could help to confirm the origin of these stars and characterize the progenitor \citep{Genina2019}.

Such an accretion event is also in line with expectations from theory and simulations.
According to the Lambda Cold Dark Matter model, dwarf galaxies form through mergers, and simulations suggest that we should observe more signs of past interactions in satellite systems than we observe today (\citealt{Shipp2023}, \citealt{Riley2025}). 
Recent works have predicted $>$10 mergers for galaxies with stellar masses comparable to Sxt dSph (\citealt{Griffen2018}, \citealt{Deason2023}). However, the observational signatures of these mergers would likely be extremely faint for detection from traditional broadband photometry-based searches. In this context, photometric metallicity-based studies that provide cleaner samples of members (such as in this work) may present an alternative for probing faint, diffuse stellar populations (e.g., \citealt{Chiti2021}, \citealt{Longeard2022}, \citealt{Atzberger2026} \citealt{Do2026}).

\section{Conclusions}
\label{sec:conc}

In this Letter, we used narrowband photometric data gathered from the MAGIC survey and additional programs to investigate the spatial distribution of VMP stars ($\rm [Fe/H] < -2.0$) in MW satellites. 
Given the wide field of view of our imaging, we present spatially unbiased samples of the lowest-metallicity stars across four southern classical MW dSphs, and provide an initial exploration of chemo--structural relations within VMP stars in these systems. 
We identified member stars using DECam photometry and \textit{Gaia} DR3 astrometry, obtaining the largest samples of VMP stars to date across these systems, with 121, 383, 460, and 294 stars for the Car, Fnx, Scl, and Sxt dSphs, respectively. 
The complete MDF for Car, Fnx and Sxt dSphs will be analyzed in an upcoming work. 

We find that the chemo--structural correlations of the lowest metallicity stars in these dSphs do not follow a universal pattern. 
For instance, the Scl dSph shows a clear correlation between spatial location and metallicity, as shown in previous studies presenting a radial gradient (e.g., \citealt{Martinez2016_grad}, \citealt{Barbosa2025}). 
In the Car and Sxt dSphs, the spatial concentration does not increase in a monotonic manner with the metallicity, with both systems exhibiting extended populations. 
These features likely point to differing evolutionary pathways for each dSph and in the formation of their outskirts, shaped by both secular evolution and mergers/host interactions.   

We investigate the Sxt dSph in more detail, since its spatial distribution displays a number of members straddling [Fe/H]$~\approx-2.5$ beyond $\rm 5 \ r_h$ aligned with its minor axis. 
When the VMP population of the Sxt dSph is subdivided into metallicity quartiles, the subset with $-2.77 < \rm[Fe/H] < -2.47$ presents a large half-light radius and a tentatively different on-sky orientation relative to its overall population. 
While this population appears to be elongated in the direction of the system's motion, indicating some shaping by the MW's potential, its metallicity segregation points to it being a genuine feature of the evolution of the Sxt dSph, potentially the result of a merger with a lower-mass galaxy, as also noted previously in Fnx dSph (\citealt{pino2015}). 
In the future, detailed spectroscopy of stars in the outskirts of these systems and deeper $u$-band metallicities from the Vera C. Rubin Observatory's LSST, together with simulations testing whether such metallicity segregation can arise through secular evolution, will help clarify the formation histories of these small-scale galaxies.


\begin{acknowledgments}

This study was financed, in part, by the São Paulo Research Foundation (FAPESP), Brasil. Process Number \#2020/15245-2 and \#2022/16502-4. 
A.C. is supported by a Brinson Prize Fellowship grant through the Brinson Foundation.
G.L. acknowledges support from KICP/UChicago through a KICP Postdoctoral Fellowship. 
W.C. gratefully acknowledges support from a Gruber Science Fellowship at Yale University. This material is based upon work supported by the National Science Foundation Graduate Research Fellowship Program under Grant No. DGE2139841. Any opinions, findings, and conclusions or recommendations expressed in this material are those of the author(s) and do not necessarily reflect the views of the National Science Foundation. 
D.C. acknowledges support from NSF grant AST-2508747. 
S.R. also acknowledgs the partial support from CNPq (Proc. 303816/2022-8) and CAPES. 
D.J.S. acknowledges support from NSF grant AST-2508746. 

The DELVE project is partially supported by the NASA Fermi Guest Investigator Program Cycle 9 No. 91201.
This work is partially supported by Fermilab LDRD project L2019-011. 
This material is based upon work supported by the National Science Foundation under Grant No. AST-2108168, AST-2108169, AST-2307126, and AST-2407526.

This project used data obtained with the Dark Energy Camera (DECam), which was constructed by the Dark Energy Survey (DES) collaboration. 
Funding for the DES Projects has been provided by the US Department of Energy, the U.S. National Science Foundation, the Ministry of Science and Education of Spain, the Science and Technology Facilities Council of the United Kingdom, the Higher Education Funding Council for England, the National Center for Supercomputing Applications at the University of Illinois at Urbana–Champaign, the Kavli Institute for Cosmological Physics at the University of Chicago, the Center for Cosmology and Astro-Particle Physics at the Ohio State University, the Mitchell Institute for Fundamental Physics and Astronomy at Texas A\&M University, Financiadora de Estudos e Projetos, Fundação Carlos Chagas Filho de Amparo à Pesquisa do Estado do Rio de Janeiro, Conselho 12 Nacional de Desenvolvimento Científico e Tecnológico and the Ministério da Ciência, Tecnologia e Inovação, the Deutsche Forschungsgemeinschaft and the Collaborating Institutions in the Dark Energy Survey.

The Collaborating Institutions are Argonne National Laboratory, the University of California at Santa Cruz, the University of Cambridge, Centro de Investigaciones Enérgeticas, Medioambientales y Tecnológicas–Madrid, the University of Chicago, University College London, the DES-Brazil Consortium, the University of Edinburgh, the Eidgenössische Technische Hochschule (ETH) Zürich, Fermi National Accelerator Laboratory, the University of Illinois at Urbana-Champaign, the Institut de Ciències de l’Espai (IEEC/CSIC), the Institut de Física d’Altes Energies, Lawrence Berkeley National Laboratory, the Ludwig-Maximilians Universität München and the associated Excellence Cluster Universe, the University of Michigan, NSF NOIRLab, the University of Nottingham, the Ohio State University, the OzDES Membership Consortium, the University of Pennsylvania, the University of Portsmouth, SLAC National Accelerator Laboratory, Stanford University, the University of Sussex, and Texas A\&M University.

Based on observations at NSF Cerro Tololo Inter-American Observatory, NSF NOIRLab (NOIRLab Prop. ID 2019A-0305, PI: Alex Drlica-Wagner; NOIRLab Prop. IDs 2023A-933926, 2023B-646244, PI: Anirudh Chiti; NOIRLab Prop. IDs 2024A-974884, 2024B-255918, 2025B-444868, PI: Pace), which is managed by the Association of Universities for Research in Astronomy (AURA) under a cooperative agreement with the U.S. National Science Foundation.

This manuscript has been authored by Fermi Research Alliance, LLC under Contract No. DE-AC02-07CH11359 with the U.S. Department of Energy, Office of Science, Office of High Energy Physics. The United States Government retains and the publisher, by accepting the article for publication, acknowledges that the United States Government retains a non-exclusive, paid-up, irrevocable, world-wide license to publish or reproduce the published form of this manuscript, or allow others to do so, for United States Government purposes.

This work has made use of data from the European Space Agency (ESA) mission {\it Gaia} (\url{https://www.cosmos.esa.int/gaia}), processed by the {\it Gaia} Data Processing and Analysis Consortium (DPAC, \url{https://www.cosmos.esa.int/web/gaia/dpac/consortium}). Funding for the DPAC has been provided by national institutions, in particular the institutions participating in the {\it Gaia} Multilateral Agreement.

This research made use of RStudio \citep{rstudio}, TOPCAT (\url{http://www.starlink.ac.uk/topcat/}, \citealp{topcat}), and VizieR catalogue access tool, CDS, Strasbourg, France \citep{10.26093/cds/vizier}. The original description of the VizieR service was published in \citet{vizier2000}. This work also made use of NASA's Astrophysics Data System Bibliographic Services and of the VALD database, operated at Uppsala University, the Institute of Astronomy RAS in Moscow, and the University of Vienna.

\end{acknowledgments}

%

\facilities{Blanco (DECam), Astro Data Lab, Gaia}

\software{RStudio \citep{rstudio},  
          Scipy \citep{2020SciPy},
          TOPCAT \citep{topcat}
          }


\appendix

\section{Member selection}
\label{sec:member}

\indent

\begin{figure*}[ht]
\centering
  \includegraphics[width=\linewidth]{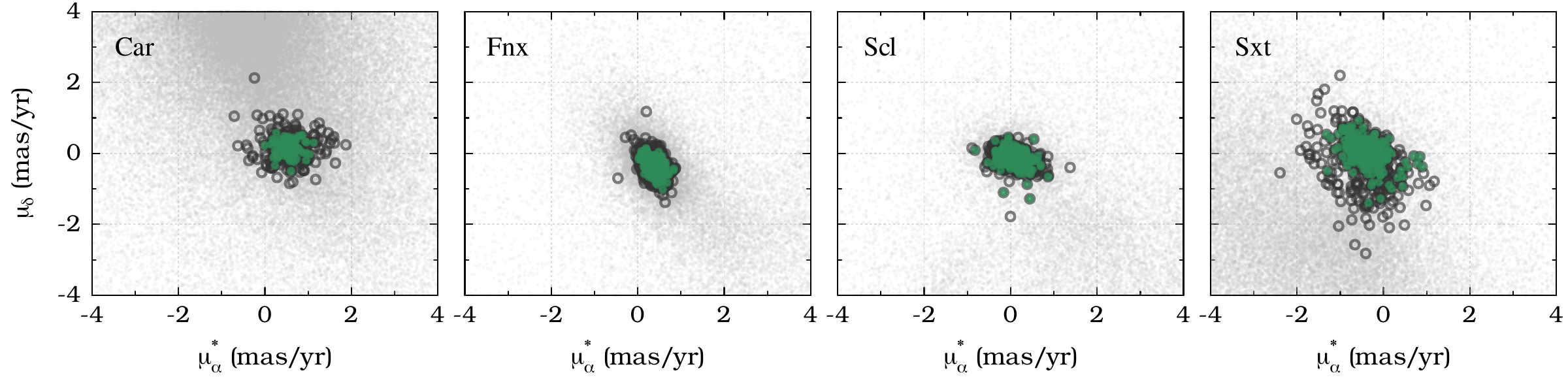}
  \caption{The distribution of stars in proper motion space for the Car, Fnx, Scl, and Sxt dSphs. All stars in each field are shown as grey dots. Selected members are represented by hollow circles, and the very metal-poor members analyzed in this work are shown as green dots.}
  \label{fig:pm}
\end{figure*}

As discussed in Section \ref{sec:data}, the member stars in each dSph were partially selected based on astrometric information from \textit{Gaia} DR3 through the membership score analysis presented in \citet{Tolstoy2023}. 
Fig. \ref{fig:pm} presents the distribution of selected stars in proper motion space. 
Members that passed the astrometric and color--magnitude selections are shown by hollow circles, and members with $\rm[Fe/H] < -2$ (i.e., those discussed in this work) are indicated by green dots. 
These VMP stars analyzed in this work are more centrally concentrated in proper motion space, likely due to this metallicity threshold limiting contaminating stars from the MW.  

\section{Metallicity validation}
\label{sec:feh}
\indent

In the processing of MAGIC data, the photometric CaHK zeropoint is derived from available Gaia XP spectra \citep{GaiaXP} on a pointing-by-pointing basis. 
Minor field-to-field offsets in the zeropoint may not be captured by the empirical offset of $+0.12$ mag applied in the derivation of photometric metallicities \citep{magic}. 
Accordingly, we adjusted the photometric CaHK zeropoint in each dwarf galaxy to homogenize the MAGIC metallicities relative to spectroscopic studies. 
We first performed this comparison for the Scl and Sxt dSphs using the calcium triplet-based metallicities in \citet{Tolstoy2023, Tolstoy2025}. 
Then, we compared estimates for the Scl dSph to \cite{Walker2023}, which presents metallicities for all four systems, and the resulting offsets are used to obtain CaHK zeropoints for Car and Fnx dSph. 
After this procedure, the CaHK zeropoint adjustments were found to be 0.060, 0.070, 0.110, and 0.095 mag for the Car, Fnx, Scl and Sxt dSphs, respectively. 

\begin{figure*}[th]
\centering
   \begin{tabular}{c c c c}
        \textbf{Norris+17} & \textbf{Walker+23} & \textbf{Shetrone+26} \\
        \includegraphics[width=0.245\linewidth]{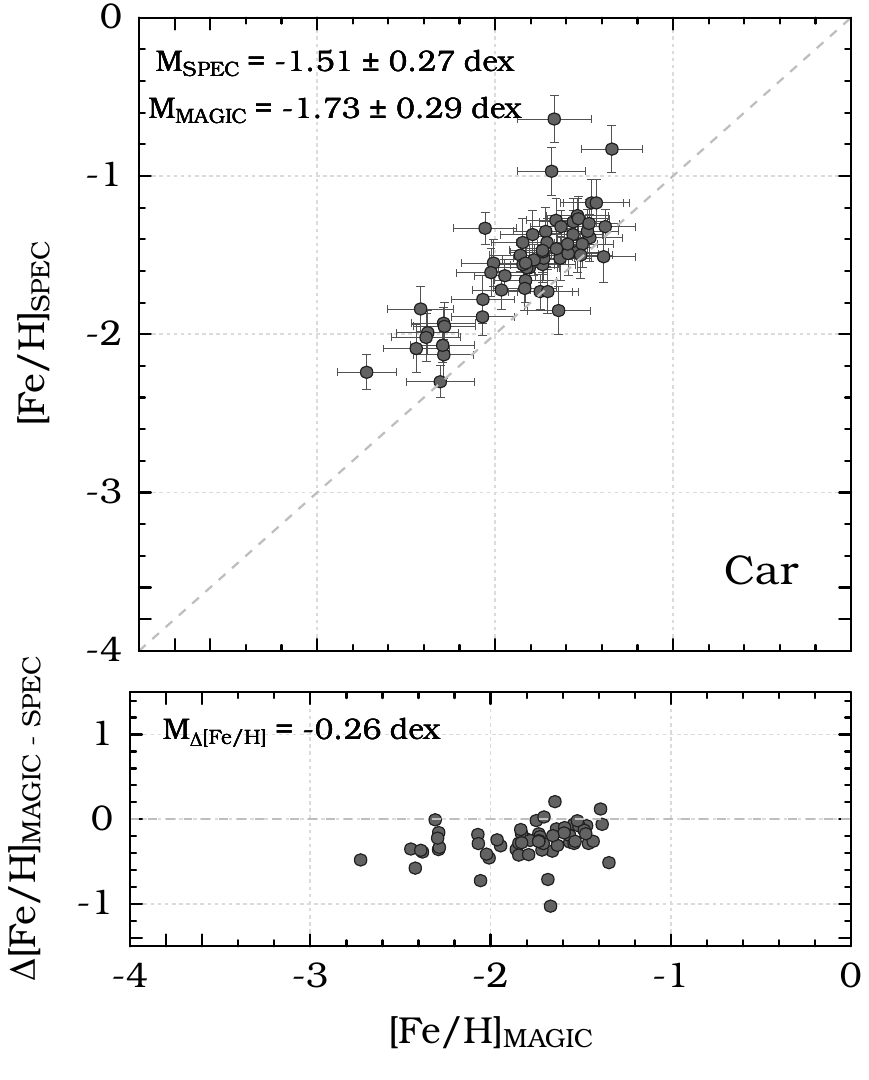} & 
        \includegraphics[width=0.21\linewidth, trim={2.1cm 0 0 0}, clip]{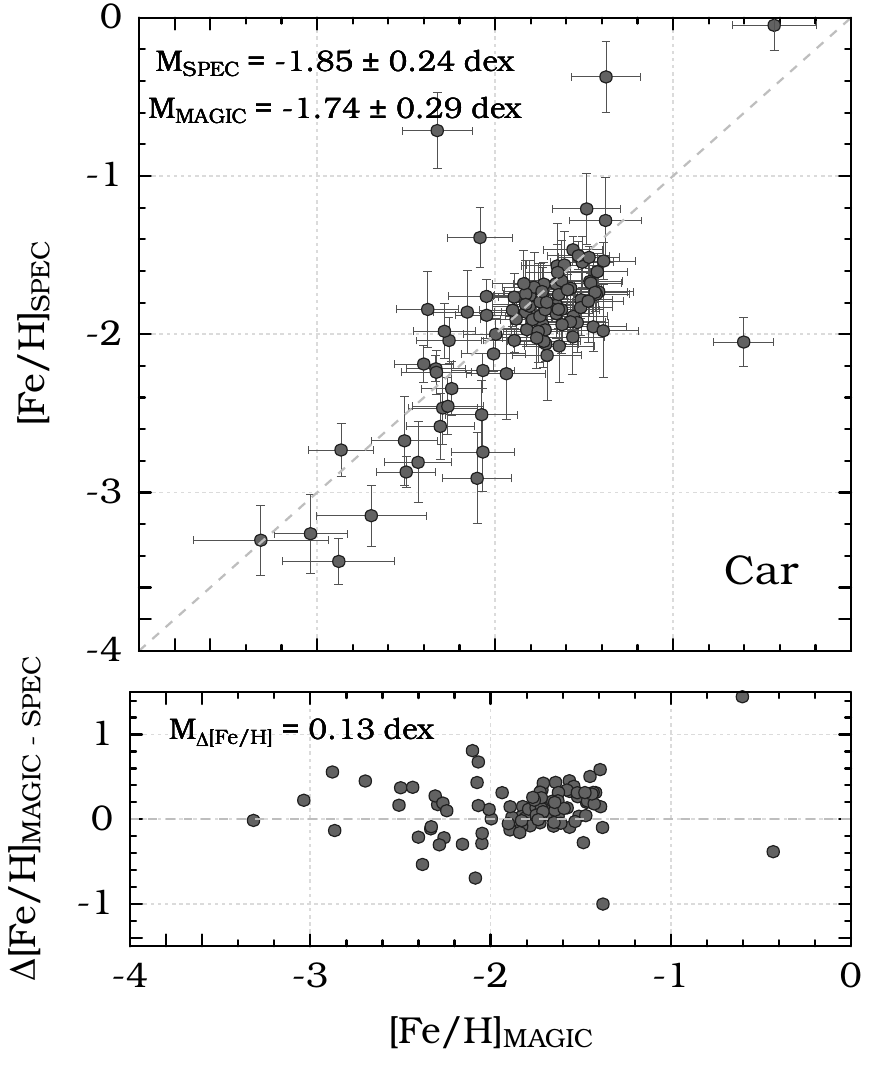} & \includegraphics[width=0.21\linewidth, trim={2.1cm 0 0 0}, clip]{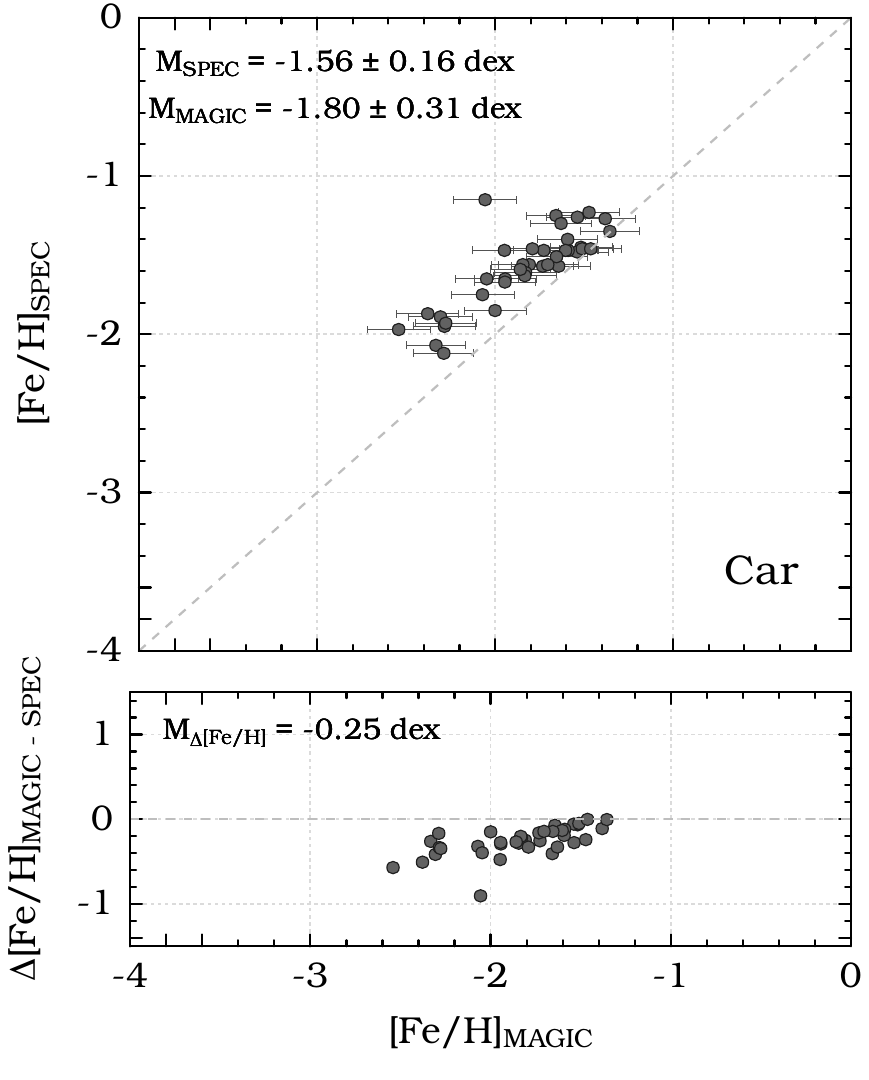} 
    \end{tabular}
  \caption{Top panels: comparison between photometric ($\rm [Fe/H]_{MAGIC}$) and spectroscopic values ($\rm [Fe/H]_{SPEC}$) for Car. Median values and median absolute deviations corresponding to each axis ($\rm M_{MAGIC} \ and \ M_{SPEC}$) are shown in the top left corner of each panel. Bottom panels: difference between $\rm[Fe/H]_{MAGIC}$ and spectroscopic estimates. $\rm M_{\Delta[Fe/H]}$ indicates the median offset. 
  MAGIC photometric metallicities are compared with spectroscopic metallicities from \cite{Norris2017}, \cite{Walker2023} and \cite{Shetrone2026} from left to right.}
  \label{fig:feh_valid_car}
\end{figure*}

\begin{figure*}[th]
\centering
   \begin{tabular}{c c c c}
        \textbf{Walker+23} & \textbf{Geha+26} & \textbf{Shetrone+26} \\
        \includegraphics[width=0.245\linewidth]{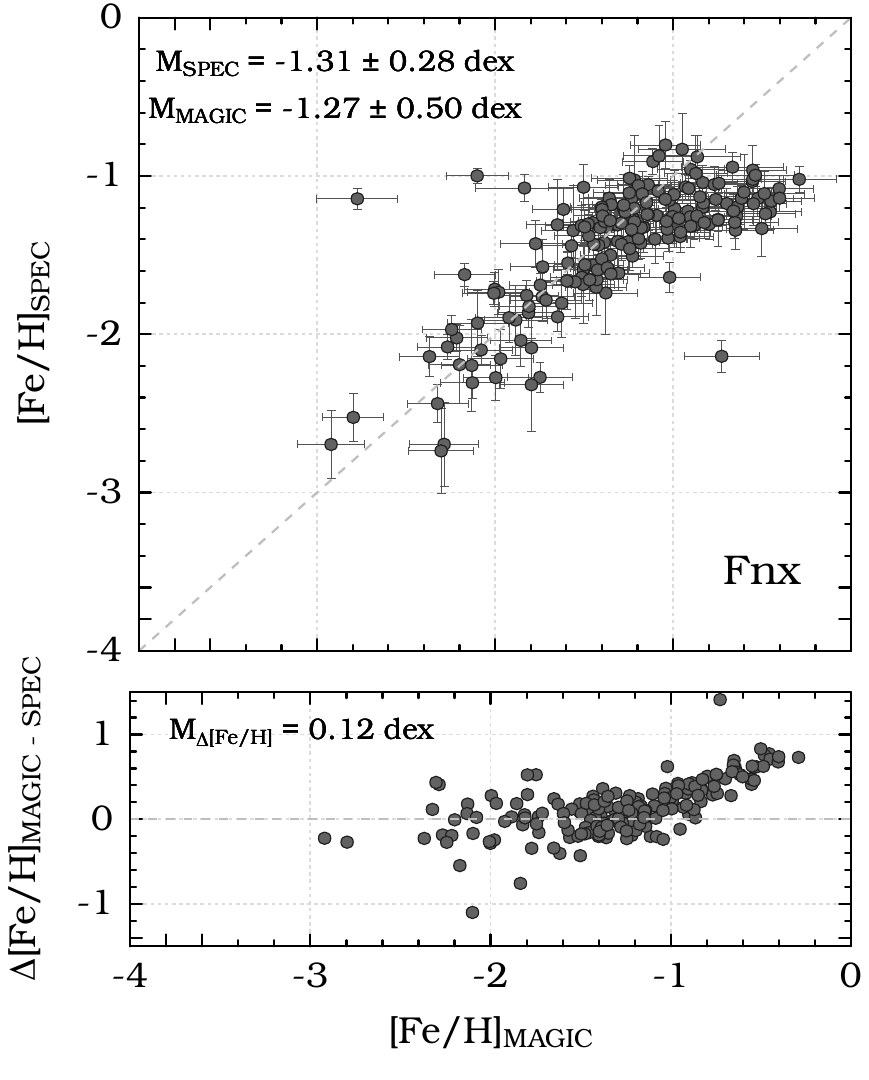} & \includegraphics[width=0.21\linewidth, trim={2.1cm 0 0 0}, clip]{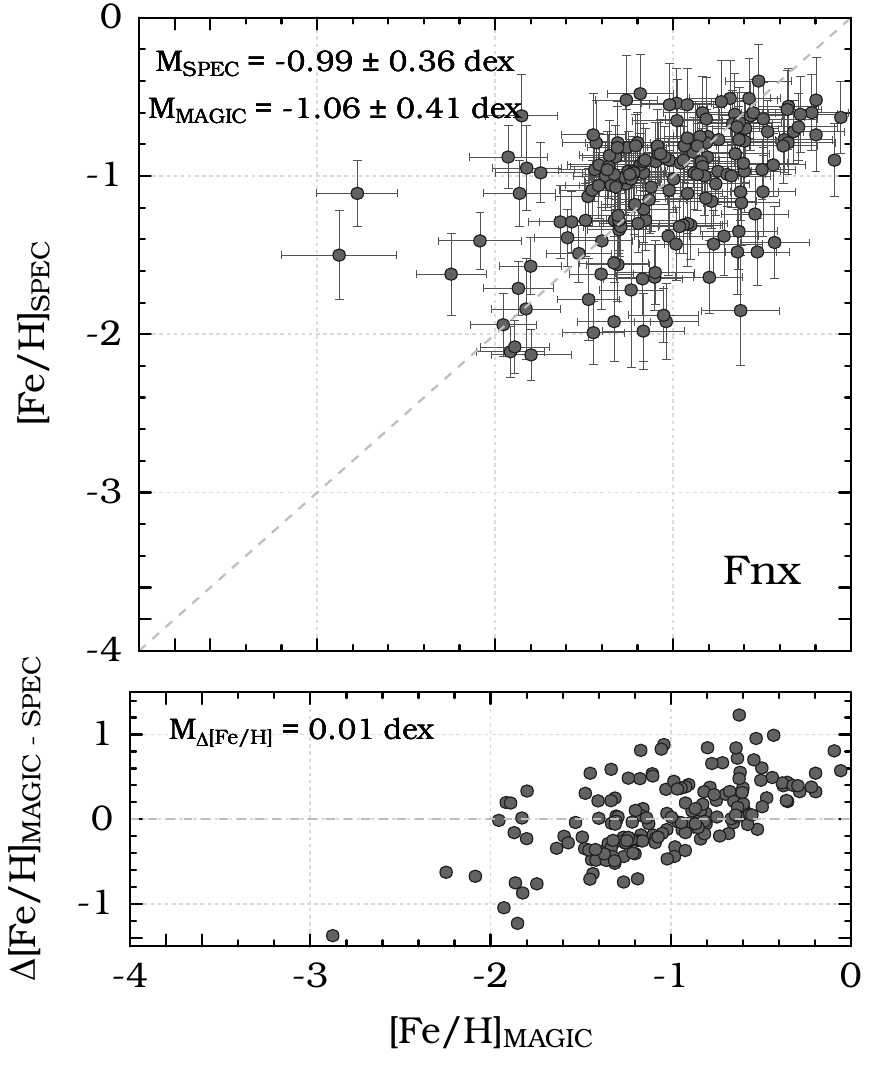} & \includegraphics[width=0.21\linewidth, trim={2.1cm 0 0 0}, clip]{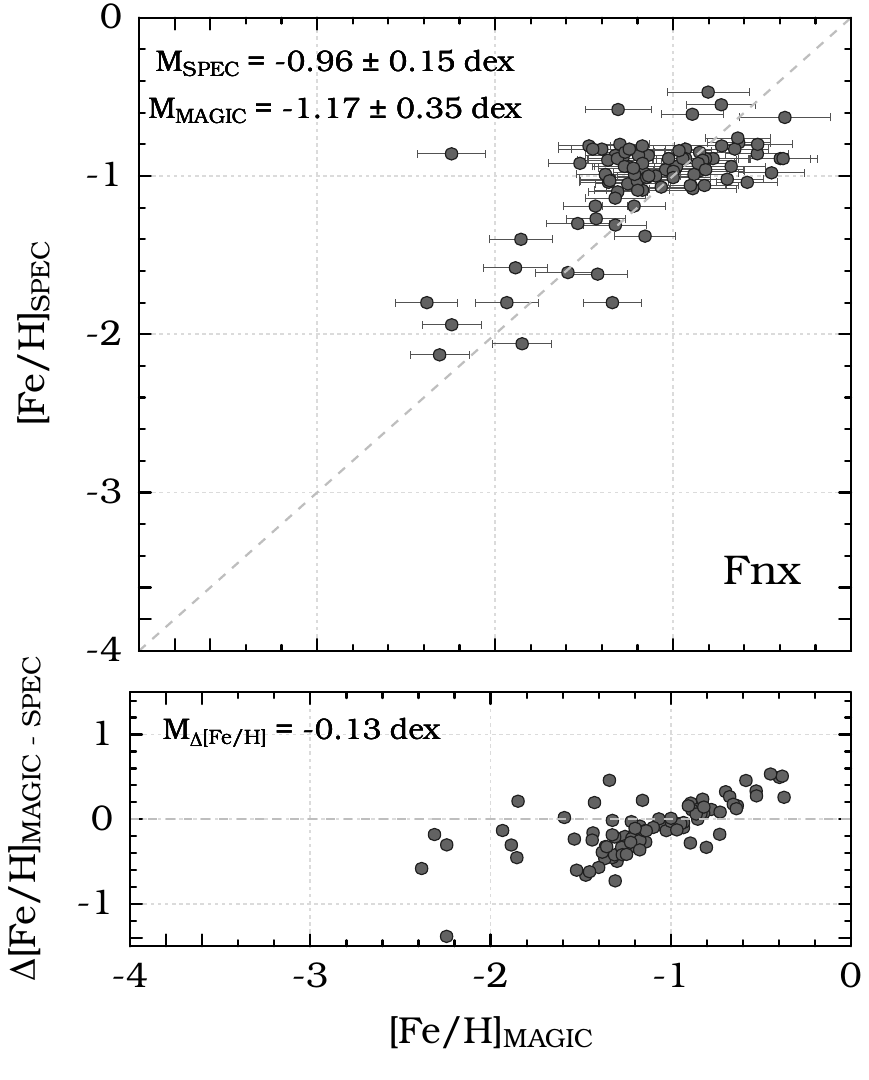} 
    \end{tabular}
  \caption{Same as Fig. \ref{fig:feh_valid_car} for Fnx members. MAGIC estimates are compared to \cite{Walker2023}, \cite{Geha2026} and \cite{Shetrone2026}, from left to right.}
  \label{fig:feh_valid_fnx}
\end{figure*}

\begin{figure*}[th]
\centering
   \begin{tabular}{c c c c}
        \textbf{Theler+20} & \textbf{Walker+23} & \textbf{Tolstoy+25} & \textbf{Geha+26} \\
        \includegraphics[width=0.245\linewidth]{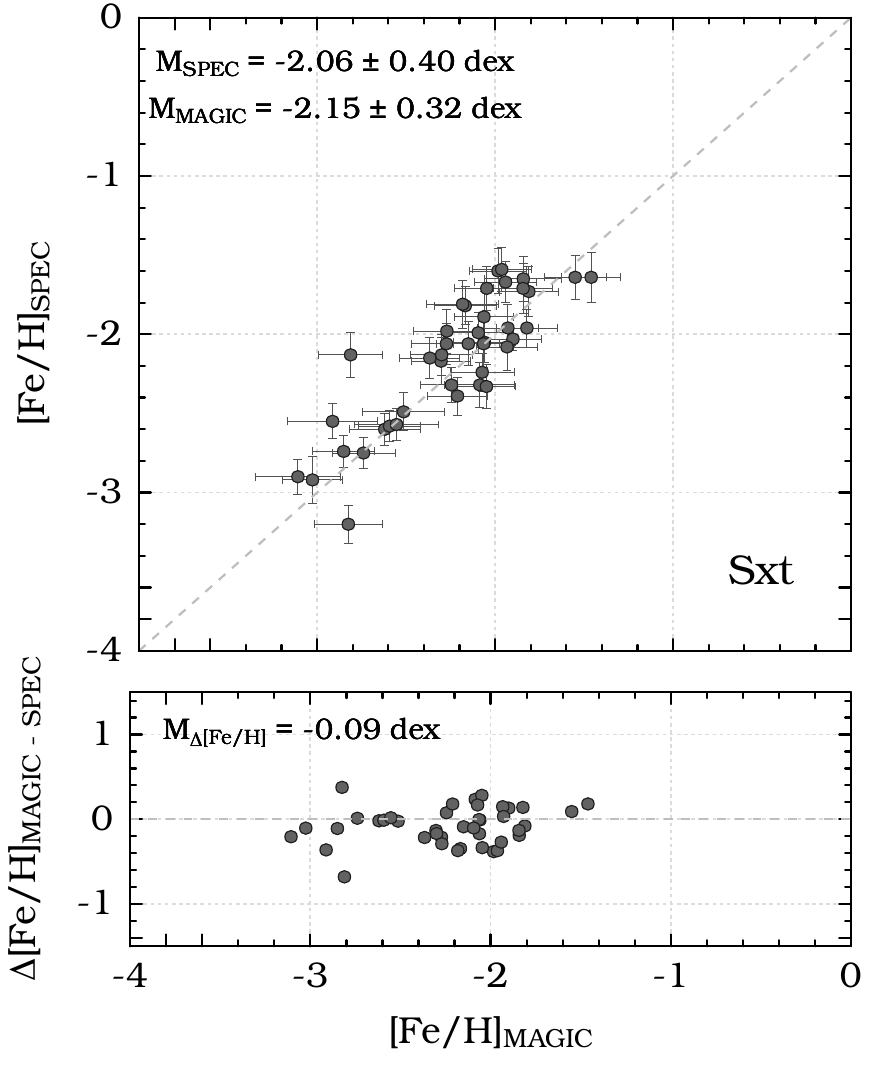} & \includegraphics[width=0.21\linewidth, trim={2.1cm 0 0 0}, clip]{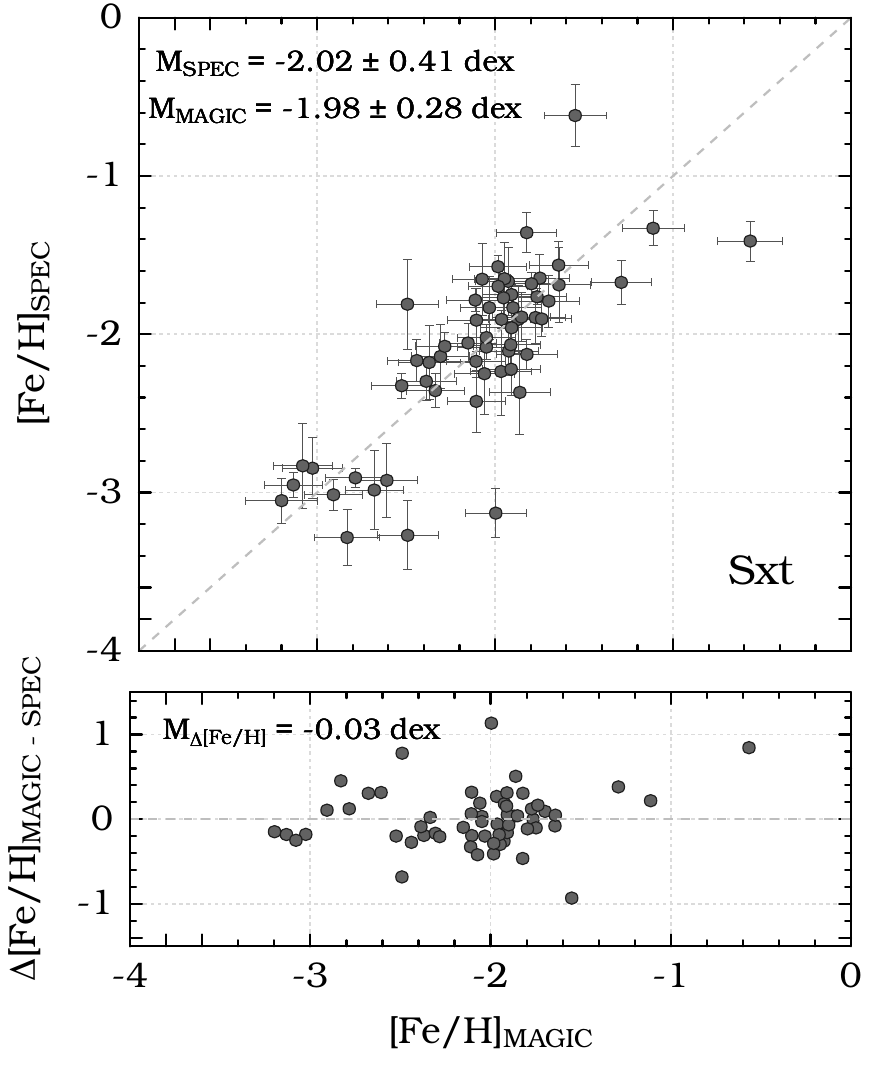} & \includegraphics[width=0.21\linewidth, trim={2.1cm 0 0 0}, clip]{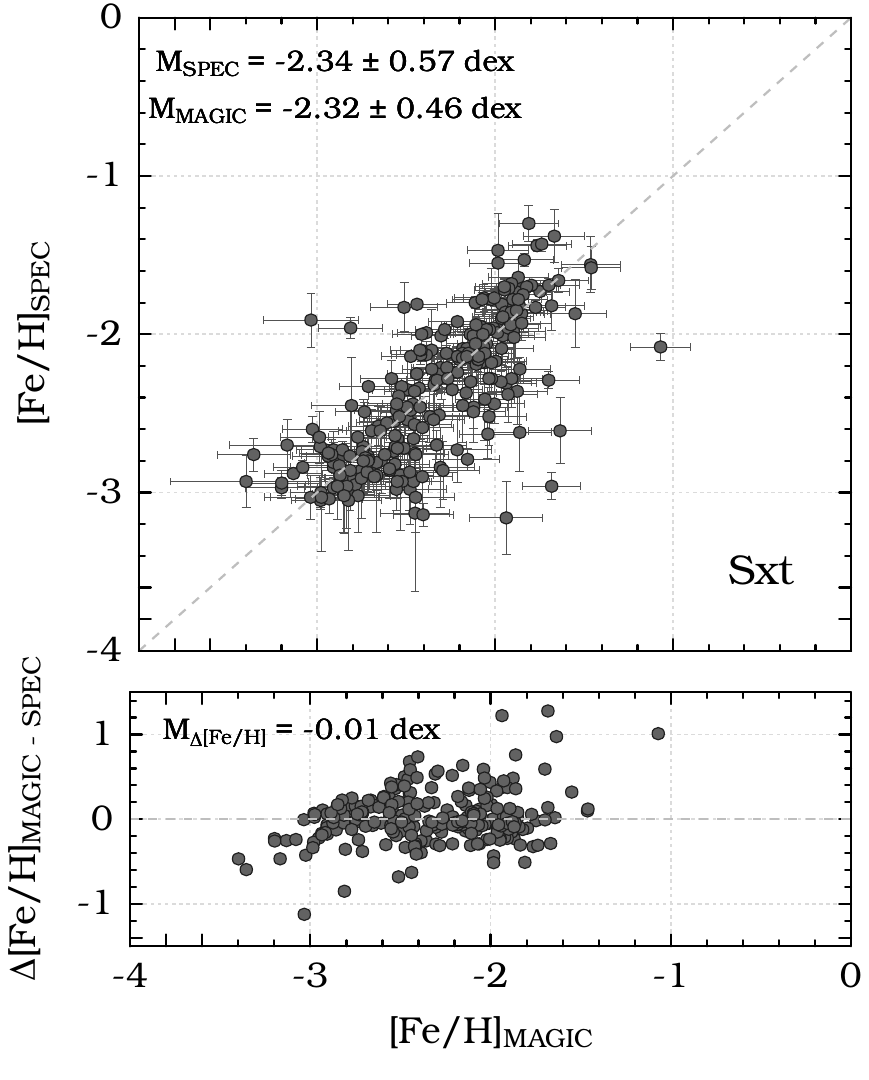} & \includegraphics[width=0.21\linewidth, trim={2.1cm 0 0 0}, clip]{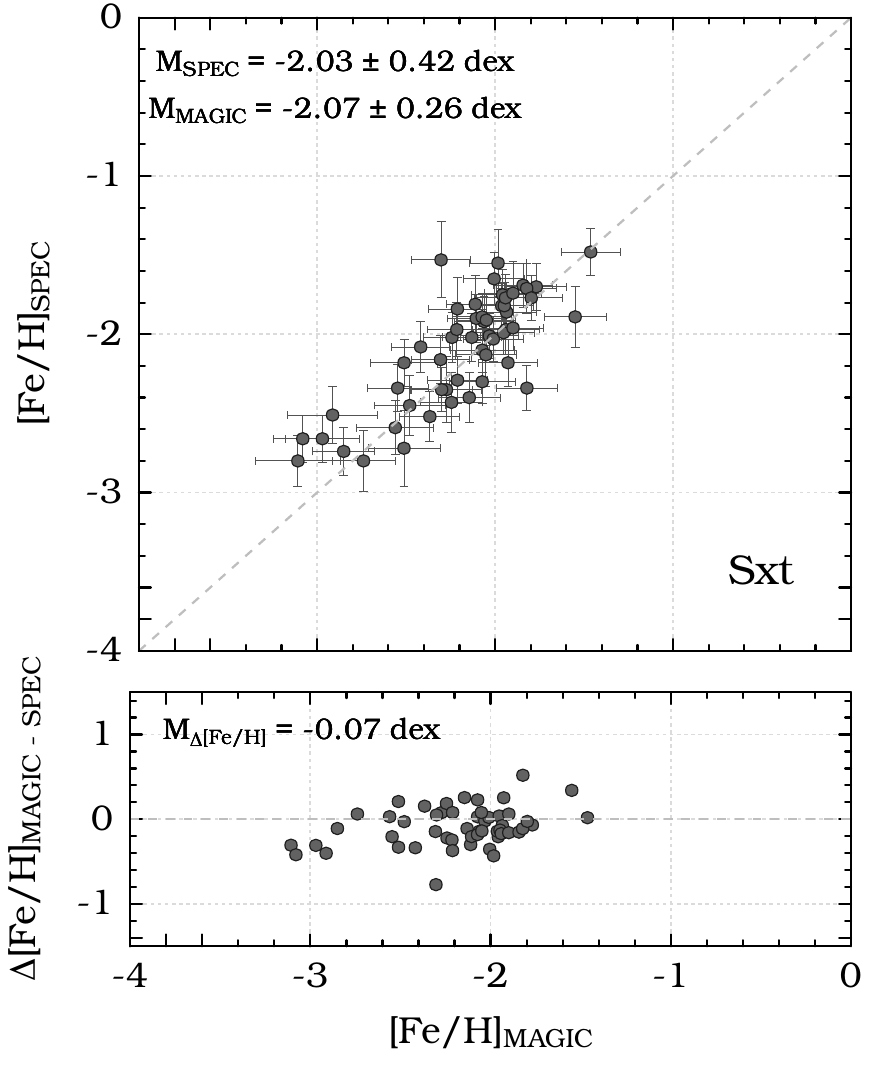} \\  
        \textbf{Shetrone+26} & \textbf{DESI} \\
        \includegraphics[width=0.245\linewidth]{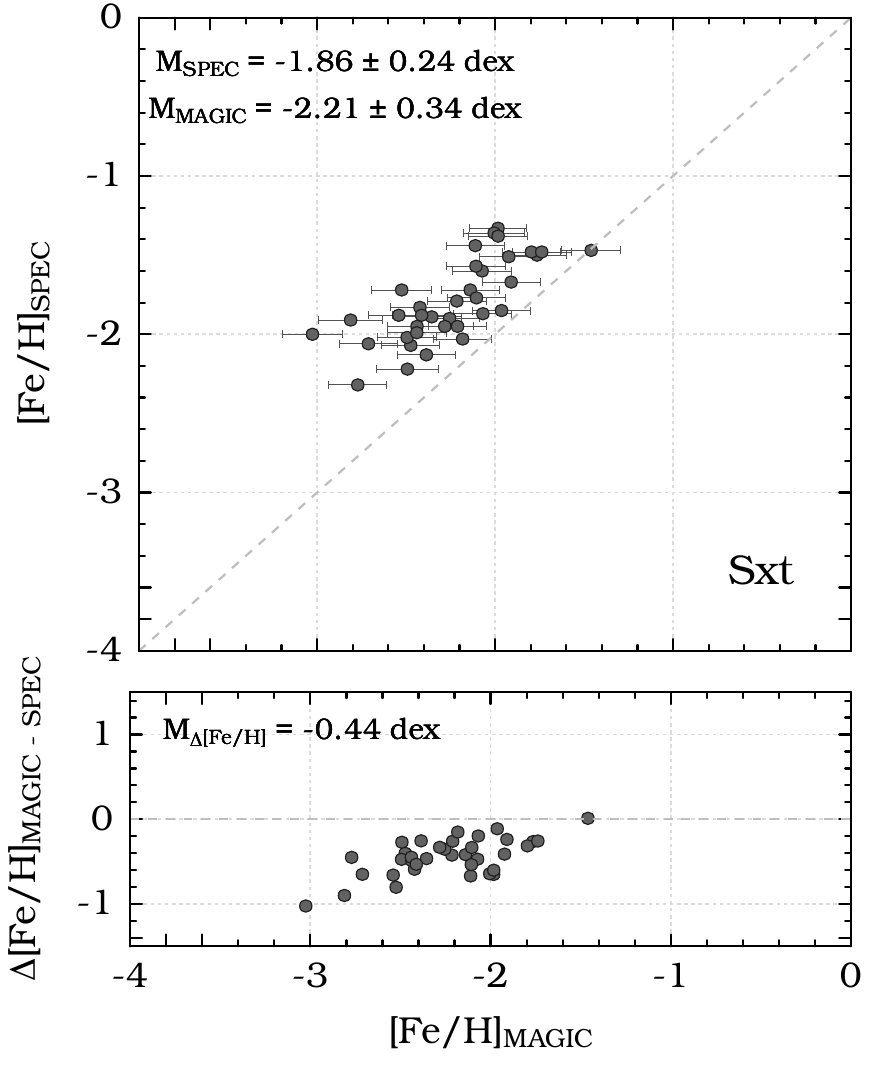} & \includegraphics[width=0.21\linewidth, trim={2.1cm 0 0 0}, clip]{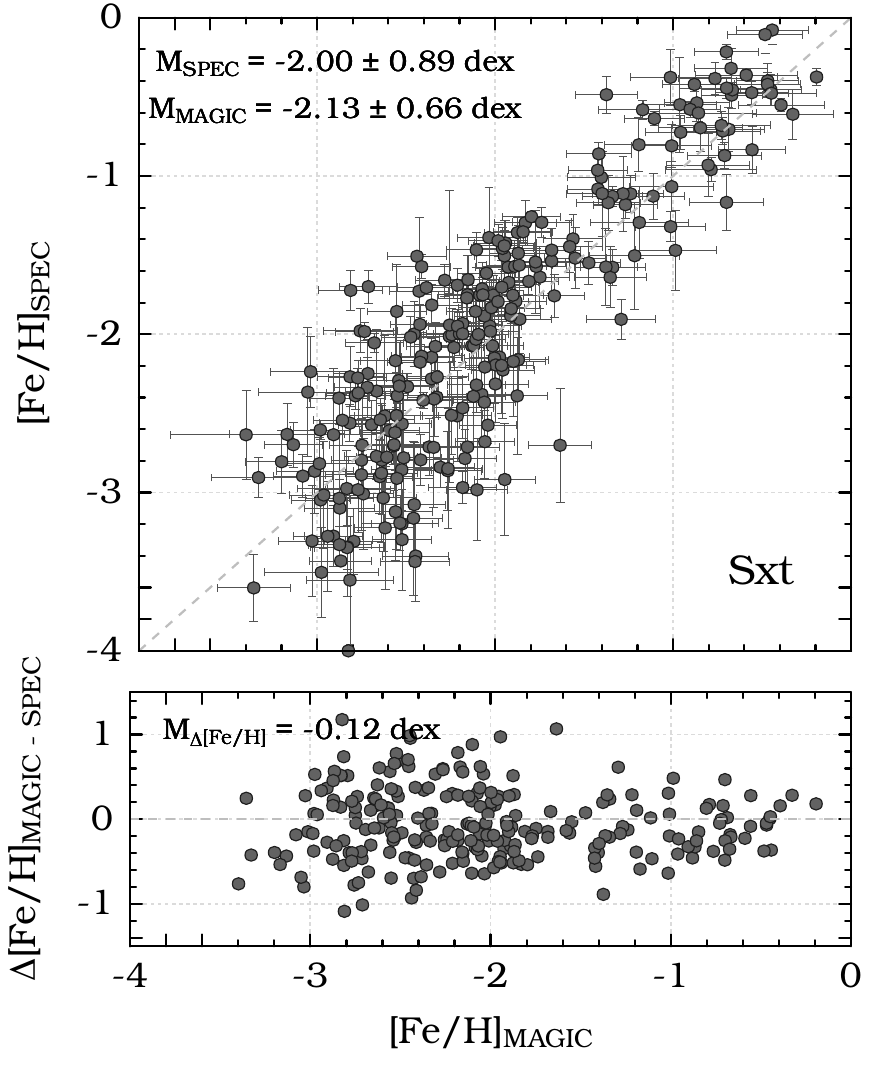} 
    \end{tabular}
  \caption{Same as Fig. \ref{fig:feh_valid_car} for Sxt members. MAGIC estimates are compared to \cite{Theler2020}, \cite{Walker2023}, \cite{Tolstoy2025}, \cite{Geha2026} (top panels), \cite{Shetrone2026} and DESI data \citep{desi} (bottom panels), from left to right.}
  \label{fig:feh_valid_sxt}
\end{figure*}

The resulting photometric metallicities are compared with spectroscopic values from the literature in Figs. \ref{fig:feh_valid_car}, \ref{fig:feh_valid_fnx}, and \ref{fig:feh_valid_sxt}, which show the metallicity scatter and offset (measured by the median absolute deviation and the median, respectively) observed relative to various literature metallicities in the Car, Fnx, and Sxt dSphs, respectively. 
In the comparisons with \cite{Walker2023}, a maximum metallicity error in their data of 0.3 dex was imposed, and comparisons were made with the raw average values in their catalog (i.e., not shifted to the APOGEE metallicity scale; \citealt{Abdurrouf2022_apogee}). 
MAGIC metallicities for the Scl dSph have been validated in \cite{Barbosa2025}, and we refer the reader to comparison plots in that paper. 

We discuss our comparisons in more detail here. When crossmatching our Car dSph members with \cite{Norris2017}, \cite{Walker2023} and \cite{Shetrone2026}, we find 59, 100 and 38 stars in common, respectively. 
In Fig. \ref{fig:feh_valid_car}, we note that stars tend to have photometric metallicities underestimated compared to \cite{Norris2017} and \cite{Shetrone2026}. 
When considering only VMP stars, the offsets reduce to $-0.36$, $0.11$ and $-0.37$ dex for \cite{Norris2017}, \cite{Walker2023} and \cite{Shetrone2026}, respectively.

In the Fnx dSph (Fig. \ref{fig:feh_valid_fnx}), we find 173, 180, and 92 members in common with \cite{Walker2023}, \cite{Geha2026}, and \cite{Shetrone2026}, respectively. 
Most of the stars have relatively higher metallicities (i.e., [Fe/H] $> -1.25$), occupying a regime where the accuracy of MAGIC metallicity estimates decreases meaningfully and is susceptible to systematics (see \citealt{Barbosa2025, magic}). 
In both \cite{Geha2026} and \cite{Shetrone2026}, there are less than five members with [Fe/H] $< -2$. For \cite{Walker2023}, the 19 stars with [Fe/H] $< -2$ present an offset of $-0.19$ dex. 

Here, the Sxt dSph (Fig. \ref{fig:feh_valid_sxt}) shows the best agreement with the samples from the literature. 
We find 41, 174, 59, 57, 36 and 252 stars crossmatching the selected members with  \cite{Theler2020}, \cite{Walker2023}, \cite{Tolstoy2025}, \cite{Geha2026}, \cite{Shetrone2026} and DESI \citep{desi}, respectively. 
We note that MAGIC photometric metallicities, in general, agree well or slightly underestimate relative to the spectroscopic studies. 
The largest metallicity offset ($-0.44$ dex), found relative to \cite{Shetrone2026} in Sxt dSph is likely due to the different metallicity zeropoint of APOGEE data
; we find significantly smaller offsets relative to other studies. 
We note for completeness that \cite{Tolstoy2025} and \cite{Geha2026} apply different calcium triplet-based calibrations to derive metallicities, resulting in slightly altered values. 
If only VMP members are considered, the offsets would correspond to $-0.10, \ -0.12, \ -0.01,\ -0.11,\ -0.47$, and $-0.07$ dex, respectively.

\begin{figure*}[t]
\centering
  \includegraphics[width=\linewidth]{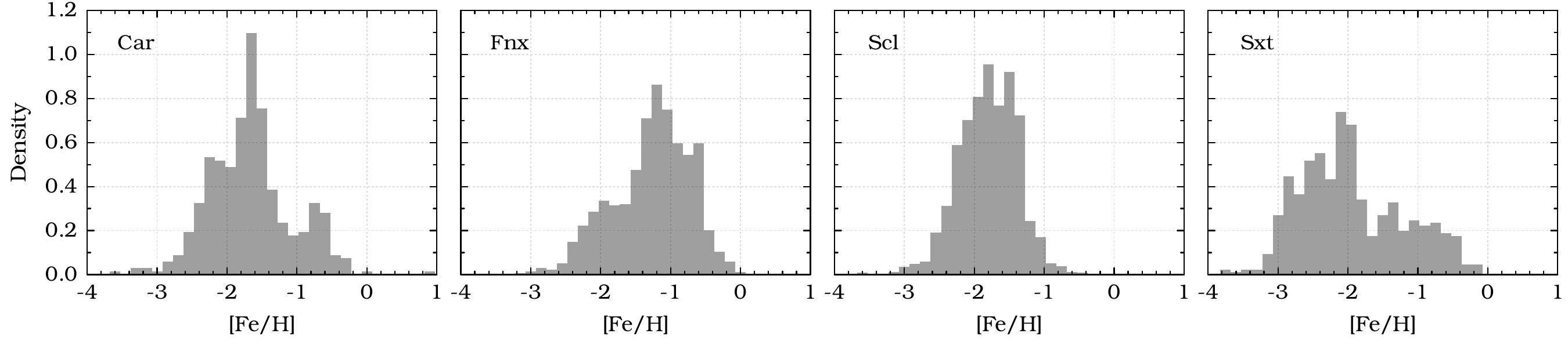}
  \includegraphics[width=\linewidth]{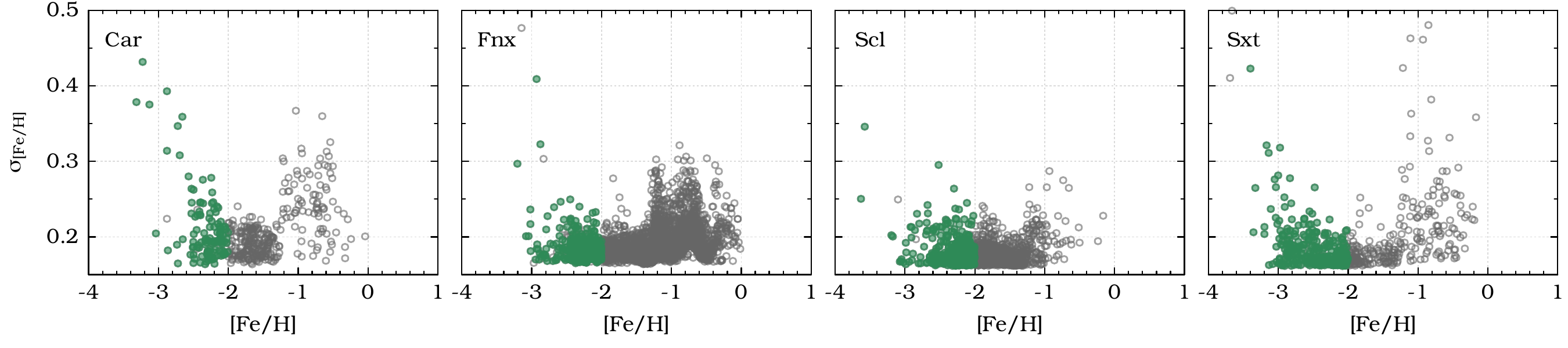}
  \caption{Top panels: MAGIC metallicity distribution functions of candidate members selected in each dwarf galaxy. Note that since the selections extend into the far outskirts of these systems, metal-rich MW foreground stars likely form part of the presented MDFs. Bottom panels: MAGIC metallicity uncertainty for stars in these samples, with the very metal-poor members highlighted in green.}
  \label{fig:mdf}
\end{figure*}

In Fig. \ref{fig:mdf}, we present the full MDF obtained with the astrometric and photometric members of each dwarf galaxy into their far outskirts. 
Given the lack of a metallicity selection, these MDFs are likely contaminated by more metal-rich foreground MW stars in their outer regions. However, in agreement with previous works, most stars in Fnx dSph possess $\rm [Fe/H]_{MAGIC} > -1.5$. 
Additionally, the Car and Scl dSphs are more metal-poor, as expected, with a peak [Fe/H]~$\approx -1.6$. The Sxt dSph has a peak indicating it is the most metal-poor system.
The full MDFs of these galaxies will be discussed in detail in upcoming work.

\section{Stars per metallicity subset}
\label{sec:stat}

\begin{figure*}[th]
\centering
  \includegraphics[width=0.277\linewidth]{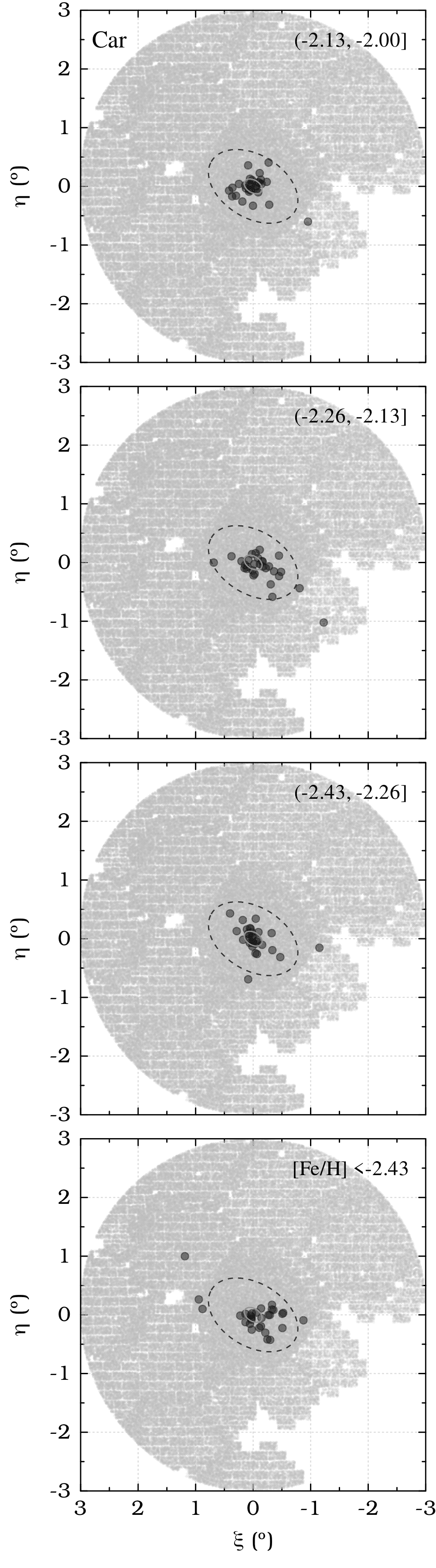}
  \includegraphics[width=0.23\linewidth, trim={6cm 0 0 0}, clip]{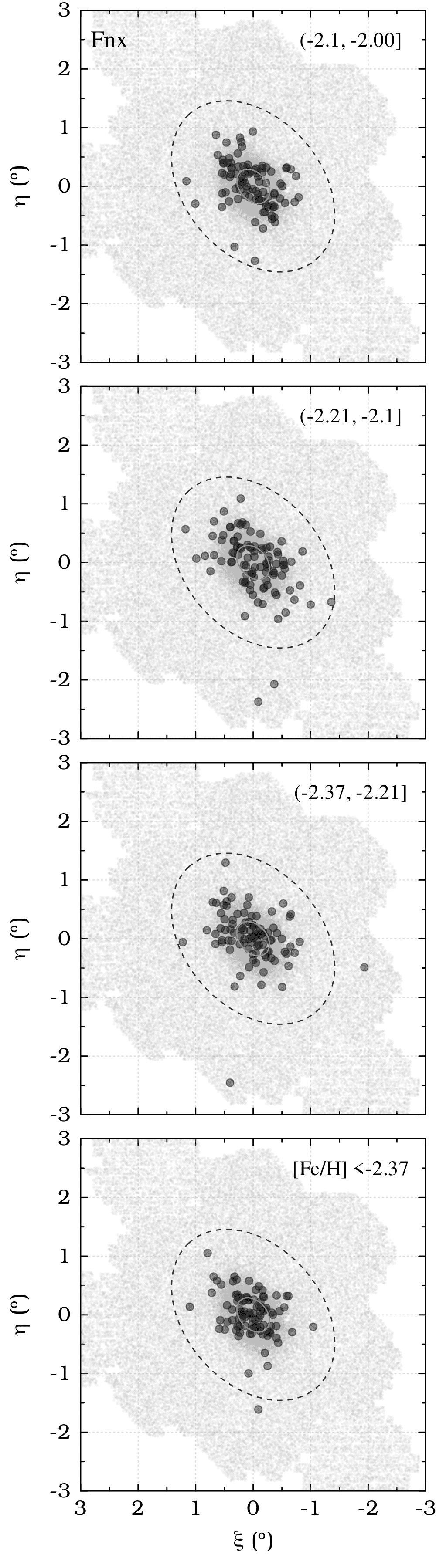}
  \includegraphics[width=0.23\linewidth, trim={6cm 0 0 0}, clip]{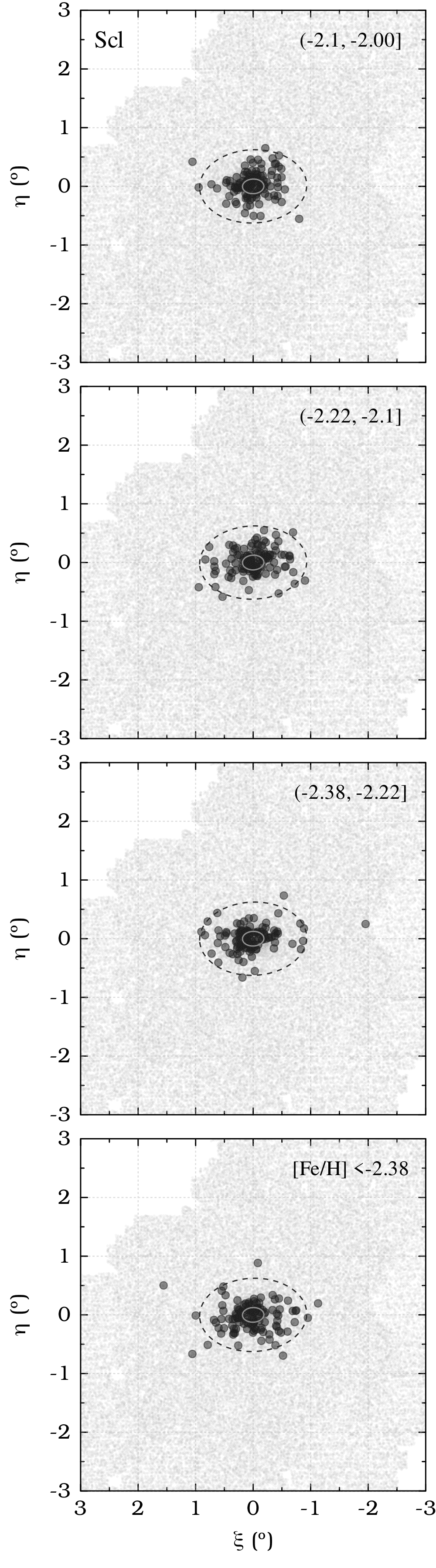}
  \includegraphics[width=0.23\linewidth, trim={6cm 0 0 0}, clip]{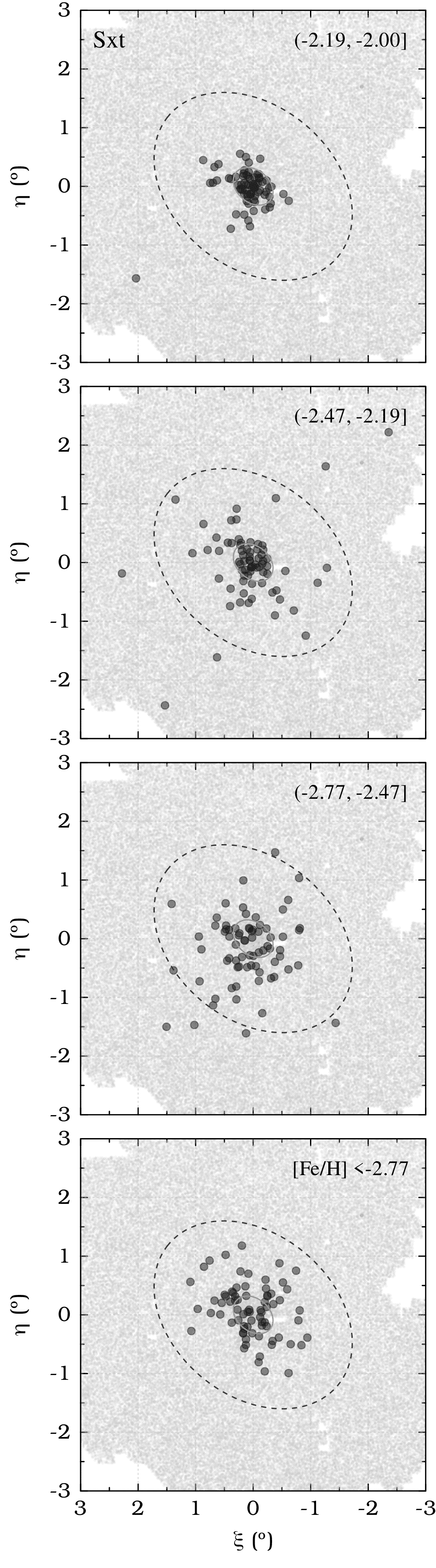}
  \caption{Spatial distribution for Car, Fnx, Scl, and Sxt dSph. Each sample was divided into quartiles. Inner solid and dashed ellipses represent $1 \ \rm r_h$ and $5 \ \rm r_h$, respectively. The metallicity interval that comprises the stars in each panel is indicated in top right corner.}
  \label{fig:spt_quant}
\end{figure*}

In Table \ref{tab:groups}, we summarize the number of stars found in the discrete metallicity intervals discussed in this paper. 
We also define the ranges of the metallicity quartiles (Q1, Q2, Q3, Q4) explored in Section \ref{sec:feh_dist}, in addition to the number of stars in each quartile. 
The on-sky spatial distribution for the quartile groups for each dSph is shown in Fig. \ref{fig:spt_quant}. 

\begin{table}[ht]
\caption{Number of stars in each metallicity subset. Metallicity intervals defined by the quartiles are presented below.} \label{tab:groups}
\centering
\begin{tabular}{lcccc}  
\hline
   & Carina & Fornax & Sculptor & Sextans \\
  \hline \hline 
  $(-2.5, -2.0]$ & 101 & 334 & 389 & 158 \\ 
  $(-3.0, -2.5]$ & 16 & 43 & 63 & 119 \\
  $\rm[Fe/H] < -3.0$ & 4 & 6 & 8 & 17 \\
  \hline 
  \multicolumn{5}{c}{[Fe/H] quartiles} \\
  \hline 
   Q1 & ($-4.00, -2.43$] & ($-4.00, -2.37$] & ($-4.00, -2.38$] & ($-4.00, -2.77$] \\
   Q2 & ($-2.43, -2.26$] & ($-2.37, -2.21$] & ($-2.38, -2.22$] & ($-2.77, -2.47$] \\
   Q3 & ($-2.26, -2.13$] & ($-2.21, -2.10$] & ($-2.22, -2.10$] & ($-2.47, -2.19$] \\
   Q4 & ($-2.13, -2.00$] & ($-2.10, -2.00$] & ($-2.10, -2.00$] & ($-2.19, -2.00$] \\
   $N$ in quartiles & 30 or 31 & 95 or 96 & 115 & 73 or 74 \\
\hline \hline 
\end{tabular}
\end{table}

\section{Structural parameters of Sxt dSph}
\label{sec:params}

In Table \ref{tab:params}, we present the median, 16th, and 84th percentile outcomes for the structural parameters fitting procedure in \cite{Martin2016} for metallicity quartiles within the VMP population of the Sxt dSph. 
For each quartile, the same set of priors was adopted, namely ellipticity $\varepsilon = 0.3$, position angle $\theta = 50 \degree$, $\rm r_h = 20'$, based on the structural parameters derived by \cite{Munoz2018}, and $N=60$ members. 
In Fig. \ref{fig:fits}, the resulting ellipses corresponding to 3\,$r_h$ are shown over-plotted on the samples. 

\begin{table}[h]
\caption{Structural parameters (ellipticity $\epsilon$, position angle $\theta$, and half-light radius $\rm r_h$) for quartile subsets in Sextans dSph obtained using the model from \cite{Martin2016}. Uncertainties correspond to the \textbf{2.5th and 97.5th} percentiles.} \label{tab:params}
\centering
\begin{tabular}{lcccc}
\hline
   & $\rm[Fe/H] < -2.77$ & $(-2.77, -2.47]$ & $(-2.47, -2.19]$ & $(-2.19, -2.00]$ \\
  \hline \hline
  $\varepsilon$ & $0.22^{+0.19}_{-0.20}$ & $0.12^{+0.22}_{-0.12}$ & $0.34^{+0.18}_{-0.26}$ & $0.18^{+0.20}_{-0.17}$ \\
  $\theta \ (\degree)$ & $43^{+51}_{-40}$ & $159^{+72}_{-84}$ & $37^{+25}_{-24}$ & $48^{+54}_{-64}$ \\
  $\rm r_h \ (')$ & $32.2^{+8.3}_{-5.9}$ & $37^{+10}_{-7}$ & $28.7^{+8.4}_{-6.1}$ & $17.5^{+4.3}_{-3.1}$ \\
  N & $73^{+1}_{-4}$ & $72^{+2}_{-5}$ & $65^{+5}_{-7}$ & $72^{+2}_{-4}$ \\ 
\hline \hline 
\end{tabular}
\end{table}


\bibliography{refs.bib}{}
\bibliographystyle{aasjournalv7}



\end{document}